\documentclass[twocolumn,showpacs,nofootinbib,aps,prd,article,article]{revtex4}
\usepackage{graphicx,dcolumn,bm,amsfonts,amsmath,color,xcolor,amsthm,cancel,siunitx,booktabs}
\usepackage[dvipdfm, colorlinks=true, citecolor=blue, linkcolor=blue,urlcolor=blue]{hyperref}
\usepackage{slashed}
\usepackage{ulem}

\allowdisplaybreaks

\begin{document}

\title{Leading-twist transverse distribution amplitudes of vector $\rho$, $K^\ast$ and $\phi$ mesons within QCD sum rules}

\author{Wan-Bing Luo$^1$}
\author{Hai-Jiang Tian$^2$}
\author{Ru-Meng Pan$^1$}
\author{Ya-Xiong Wang$^3$}
\author{Tao Zhong$^1$\footnote{Corresponding author}}
\email{zhongtao@gzmu.edu.cn}

\address{$^1$School of Physics and Mechatronic Engineering, Guizhou Minzu University, Guiyang 550025, P.R.China\\
$^2$Department of Physics, Chongqing University, Chongqing 401331, P.R. China\\
$^3$School of Physical Science and Technology, Southwest University, Chongqing 400700, P.R.China}

\begin{abstract}
In this work, we study the leading-twist transverse distribution amplitudes (DAs) $\phi_{2;V}^\perp(x,\mu)$ of the light vector mesons $V = \rho, K^\ast, \phi$ with the QCD sum rules in the framework of background field theory. Considering the Borel parameter dependence of the zeroth order $\xi$-moment sum rule, a new sum rule formula is adopted and the numerical values of $\xi$-moments $\langle\xi^n\rangle_{2;V}^\perp$ up to the $14th$ order are obtained. At $\mu = 2~\mathrm{GeV}$, we obtain $\langle\xi^2\rangle_{2;\rho}^{\perp} = 0.238^{+0.015}_{-0.014}$, $\langle\xi^1\rangle_{2;K^\ast}^{\perp} = -0.037^{+0.011}_{-0.010}$, $\langle\xi^2\rangle_{2;K^\ast}^{\perp} = 0.233^{+0.016}_{-0.015}$, and $\langle\xi^2\rangle_{2;\phi}^{\perp} = 0.225^{+0.013}_{-0.012}$. By fitting those all calculated $\langle\xi^n\rangle_{2;V}^\perp$ with the least squares method, the behaviors of $\phi_{2;V}^\perp(x,\mu)$ are obtained. As an application, we further calculate the transition form factors and branching fractions of the semileptonic decay $D\to K^\ast\ell\nu_\ell$ with the light-cone QCD sum rules, and find that the contribution of the DA $\phi_{2;K^\ast}^\perp(x,\mu)$ is dominant.
\end{abstract}
\maketitle
\section{Introduction}
Meson distribution amplitudes (DAs) are important quantities for describing the nonperturbative structures of hadrons. They are widely used in theoretical studies of hard exclusive processes. Within the QCD factorization framework, the corresponding amplitudes can usually be expressed as convolutions of perturbatively calculable short-distance hard-scattering kernels with universal hadronic DAs~\cite{Efremov:1979qk,Chernyak:1983ej}. Therefore, DAs serve as important nonperturbative inputs connecting short-distance perturbative dynamics with long-distance hadronic structures. Light vector mesons $\rho$, $K^\ast$ and $\phi$ have richer spin and polarization structures. At leading-twist, their internal structures are described by two independent two-particle DA, namely the longitudinal DA $\phi_{2;V}^{\parallel}(x,\mu)$ and the transverse DA $\phi_{2;V}^{\perp}(x,\mu)$ with $V = \rho, K^\ast, \phi$. The transverse DA is defined through a chiral-odd tensor structure and corresponds to the transverse polarization state~\cite{Ball:1996tb}. It describes the longitudinal momentum-fraction distribution of valence quarks in the lowest $q\bar q$ Fock state of a transversely polarized vector meson.

Although the $\phi_{2;V}^{\perp}(x,\mu)$ and $\phi_{2;V}^{\parallel}(x,\mu)$ share the same asymptotic form, namely, $\phi^{\rm as}(x, \mu\to\infty) = 6x(1-x)$, their behaviors at low energy scale are not identical. The lattice QCD (LQCD) studies of the $K^\ast$ and $\phi$ mesons in Ref.~\cite{Hua:2020gnw} show that their transverse DAs deviate more clearly from the asymptotic form than the corresponding longitudinal DAs. Previous LCSR analyses~\cite{Ball:1997rj, Ball:2004rg} have shown that the nonasymptotic parts of $\phi_{2;V}^{\perp}(x,\mu)$ can bring about considerable effects in the theoretical predictions for some form factors. In practical applications, as a key input parameter for the theoretical study of relevant exclusive processes, such as the radiative decay $B\to V\gamma$~\cite{Becher:2005fg,
Descotes-Genon:2004dez}, semileptonic decay $B\to\rho\ell\nu_\ell$~\cite{Fu:2014Brho},nonleptonic two-body decay $B_{(s)}\to VV$~\cite{Beneke:2006hg}, and the hard exclusive production of a transversely polarized $\rho$ meson~\cite{Ivanov:2002jj}, etc., the precise determination of the low-energy behavior of $\phi_{2;V}^{\perp}(x,\mu)$ is directly related to the theoretical prediction accuracy of the corresponding experimental observables.

Up to now, the leading-twist transverse DAs of light vector mesons have been studied using various theoretical methods, such as LQCD~\cite{Braun:2016wnx, Hua:2020gnw}, Dyson-Schwinger equation (DSE)~\cite{Gao:2014bca, Xu:2025hjf, Lu:2021sgg}, bethe-salpeter wave functions (BSWF)~\cite{Serna:2022yfp}, HERA-fit~\cite{Forshaw:2010py, Forshaw:2012im}, light-front quark model (LFQM)~\cite{Arifi:2025olq, Li:2026wad,Choi:2007yu, Dhiman:2019ddr}, QCD sum rules (QCD SRs)~\cite{Ball:2007zt, Ball:2003sc, Ball:2005vx}, light-front Hooft equation (LFH)~\cite{Gurjar:2024wpq}, light-cone quark model (LCQM)~\cite{Ji:1992yf}, nonlocal condensates (NC)~\cite{Bakulev:1998pf, Pimikov:2013usa}, symmetric nuclear medium (SNM)~\cite{Gautam:2026ohc}, etc. Although these approaches provide descriptions of the nonperturbative structures of the leading-twist transverse DAs, some differences remain among their predictions. For the $\rho$ meson, the values of the second $\xi$-moment $\langle\xi^2\rangle_{2;\rho}^{\perp}$ obtained from different calculations range from $0.107$ to $0.325$ at $\mu=1~\mathrm{GeV}$~\cite{Ball:2007zt, Arifi:2025olq, Li:2026wad, Choi:2007yu, Gurjar:2024wpq, Ji:1992yf, Bakulev:1998pf, Pimikov:2013usa, Gautam:2026ohc, Dhiman:2019ddr}. For the $\phi$ meson, the BSWF~\cite{Serna:2022yfp} and DSE~\cite{Gao:2014bca} approaches give $\langle\xi^2\rangle_{2;\phi}^{\perp}=0.182$ and $0.253$ at $\mu=2~\mathrm{GeV}$, respectively. Similar differences are also found for the $K^*$ meson, whose low-order moments vary among different theoretical approaches. These differences are also reflected in the corresponding DA shapes. At the same scale, the behaviors of $\phi_{2;\rho}^{\perp}(x,\mu)$ obtained from the DSE~\cite{Gao:2014bca} and HERA-fit~\cite{Forshaw:2010py} show relatively lower peaks around $x=1/2$ than the BSWF~\cite{Serna:2022yfp} result and the asymptotic form. They also exhibit broader distributions near the endpoints than the asymptotic form. For the $K^\ast$ meson, the shapes of $\phi_{2;K^\ast}^{\perp}(x,\mu)$ predicted by BSWF~\cite{Serna:2022yfp}, QCD SRs~\cite{Ball:2007zt}, LQCD~\cite{Hua:2020gnw} all show single-peaked behaviors. However, there are still significant differences in the predictions given by those different methods in the peak region and near both endpoints. To sum up, the differences in studying the light vector meson leading-twist transverse DA by different methods indicate that the finite-scale nonasymptotic behaviors of $\phi_{2;V}^{\perp}(x,\mu)$ still require further quantitative constraints.

Motivated by the above cases, in this work we will study $\phi_{2;V}^{\perp}(x,\mu)$ with the QCD SRs in the framework of the background field theory (BFT)~\cite{Huang:1989gv, Zhong:2014jla}. Especially, a new scheme of the sum rule study for meson DA suggested in Ref.~\cite{Zhong:2021epq} by us will be adopted. In traditional QCD SR study scheme, the meson DA behaviors are usually described using a few low-order Gegenbauer moments and a truncated form (TF) of the Gegenbauer series~\cite{Ball:1996tb, Ball:2003sc, Ball:2005vx, Ball:2007zt}. The absence of reliable and precise high order Gegenbauer moments leads to insufficient constraints of the DA behaviors~\cite{Zhong:2021epq}. This greatly limits the accuracy and credibility of the obtained DAs, especially when their behaviors, such as the pionic leading-twist DA, deviates significantly from the asymptotic form~\cite{Zhong:2022lmn}. To address this issue, Ref.~\cite{Zhong:2021epq} proposes to adopt a suitable phenomenological model and use the least squares method to fit the $\xi$-moments calculated for the QCD SRs, so as to determine the behavior of the DA. This scheme can bypass the unreliable high order Gegenbauer moments\footnote{It is particularly worth mentioning that, thanks to the out standing work by Li~\cite{Li:2022qul}, reliable high order Gegenbauer moments can be obtained by solving the dispersion relation, which provides an alternative option for the precise study of DAs.} by SRs and incorporate a sufficient number of $\xi$-moments, thereby providing sufficiently abundant and consequently sufficiently strict constraints for the DA. So far, this scheme has been successfully applied to the the SR studies of the pion and kaon leading-twist DAs~\cite{Zhong:2021epq, Zhong:2022ecl}, $K_0^\ast(1430)$ and $a_0(980)$ twist-2 DAs~\cite{Huang:2022xny, Wu:2022qqx}, $D$-meson twist-2,3 DAs~\cite{Zhong:2022ugk}, and light vector meson leading-twist longitudinal DAs~\cite{Hu:2024tmc, Luo:2026dpg}, etc.

In our latest previous work~\cite{Luo:2026dpg}, we have completed the SR study of the light vector meson leading-twist longitudinal DA $\phi_{2;V}^\parallel(x,\mu)$. Thanks to the reviewer's suggestion, we have discovered an interesting result different form the case of the pionic leading-twist DA~\cite{Zhong:2021epq}, namely a few lowest-order $\xi$-moments are sufficient to determine the behavior of the DA, while the high order $\xi$-moments (still necessary) can serve as a consistency and reliability check. In this work, we will also conduct a detailed analysis of the influence of different numbers of $\xi$-moments participating in the fitting on the behaviors of $\phi_{2;V}^\perp(x,\mu)$.

The remainder of this paper is organized as follows. Sec.~\ref{Sec.II} presents the sum rules for the $\xi$-moments of the light vector meson leading-twist transverse DAs in the framework of BFT. Sec.~\ref{Sec.III} gives the numerical results for the $\xi$-moments, further determine and analysis the behaviors of $\phi_{2;V}^\perp(x,\mu)$. As an application, the light-cone QCD sum rules (LCSRs) calculation for semileptonic $D\to K^\ast\ell \nu_\ell$ is also given. Sec.~\ref{Sec.IV} contains the summary and conclusions.

\section{Theoretical framework}\label{Sec.II}
The vector meson leading-twist two-particle transverse DAs $\phi_{2;V}^{\bot}(x,\mu)$ is defined through the vacuum-to-meson matrix element of the nonlocal tensor current~\cite{Ball:2004rg, Ball:2005vx},
 \begin{align}\label{eq:8}
\langle0&|\bar{q}_1(z)\sigma_{\mu\nu}[z, -z]q_2(-z)|V(q,\lambda)\rangle \nonumber\\
&=if_{V}^{\bot}(e^{(\lambda)}_{\mu}p_{\nu}-e^{(\lambda)}_{\nu}p_{\mu})\!\int_{0}^{1}\mathrm{d}x e^{i(2x-1)z\cdot q}\phi_{2;V}^{\bot}(x,\mu),
\end{align}
with the Wilson line
\begin{align}
[z, -z] = \mathcal{P}\text{exp} \left[ ig_s \int_{-1}^{1} d\alpha \, z^\mu \mathcal{A}_\mu(\alpha z) \right],
\end{align}
where $\mathcal{A}_\mu = t^a \mathcal{A}_\mu^a (a = 1, \cdots, 8)$ and $\mathcal P$ denotes path ordering. The Wilson line ensures the gauge invariance of the nonlocal operator. In the fixed-point gauge $x^\mu \mathcal{A}_\mu(x) = 0$, the Wilson line along the straight path through the origin reduces to unity, $[z,-z]=1$. In the above definitions, $\sigma_{\mu\nu} = \frac{i}{2} [\gamma_{\mu}, \gamma_{\nu}]$, $z^{\mu}$ is light-like four-vector, $z^2=0$. $q$, $f^{\bot}_V$, $e^{(\lambda)}_{\mu}$, $x$, $\mu$ are the momentum, transverse decay constant, polarization vector\footnote{The polarization vector $e^{\lambda}_{\mu}$ of the vector meson can be decomposed into longitudinal and transverse projections as~\cite{Ball:1998sk, Ball:1998ff}, $e_{\mu}^{(\lambda)} = \frac{(e^{(\lambda)}\cdot z)}{z\cdot q} \left( p_{\mu} - \frac{m_{V}^2}{2z\cdot q} z_{\mu} \right) + e_{\perp \mu}^{(\lambda)}$, $e_{\bot \mu}^{(\lambda)}=e_{ \mu}^{(\lambda)} - e_{\| \mu}^{(\lambda)}$. $p_\mu = q_\mu - \frac{m_V^2}{2q\cdot z}z_\mu, \qquad p^2=0, \qquad p\cdot z=q\cdot z.$}, momentum fraction of valence quark and  scale of vector meson V, respectively. The ${q}_1$, ${q}_2$ denote the valence quark fields of the vector meson with $q_1 = d, q_2 = u$ for $\rho^+$, $q_1 = s, q_2 = d$ for $K^{\ast0}$ and $q_1 = q_2 = s$ for $\phi$, respectively. Since the tensor current has a nonzero anomalous dimension, the transverse decay constant depends on the scale $\mu$. At leading-logarithmic accuracy, its scale evolution is given by
\begin{align}
f_{V}^{\bot}(\mu) = f_{V}^{\bot}(\mu_0) \left( \frac{\alpha_s(\mu)}{\alpha_s(\mu_0)} \right)^{C_F / \beta_0},
\end{align}
where $C_F=(N_c^2-1)/(2N_c)$, $\beta_0=(11N_c-2N_f)/3$, $N_c=3$ is the number of colors and $N_f$ is the number of active flavors. By expanding the nonlocal quark operator on the left-hand side and the exponential factor on the right-hand side of Eq.~\eqref{eq:8} with respect to $z$ and matching the results, one can obtained the following matrix element definition for the $\xi$-moments $\langle\xi^n\rangle_{2;V}^{\perp}$ of the vector meson leading-twist transverse DA,
\begin{align}
\label{eq:xin_def1}
\langle 0|&\bar{q}_1(0)\sigma_{\mu\nu} (iz\cdot\tensor{D})^nq_2(0)|V(q,\lambda)\rangle&\nonumber\\
&=i(e^{(\lambda)}_{\mu}
p_{\nu}-e^{(\lambda)}_{\nu}p_{\mu})(z\cdot q)^{n}f^{\bot}_V \langle\xi^{n}\rangle^{\bot}_{2;V},
\end{align}
with
\begin{align}\label{eq:xin_def2}
\langle\xi^{n}\rangle^{\bot}_{2;V} = \int^1_0 \mathrm{d}x(2x-1)^n\phi_{2;V}^{\bot}(x,\mu),
\end{align}
where $\tensor{D}_\mu = \overrightarrow{D}_\mu - \overleftarrow{D}_\mu$ with the fundamental representation of the gauge covariant derivative $D_\mu = \partial_\mu - ig_s T^a \mathcal{A}_\mu^a$. The zeroth $\xi$-moment satisfies the normalization condition $\langle\xi^{0}\rangle^{\bot}_{2;V} = 1$. It should be pointed out that the $\xi$-moments are scale dependent. For the sake of simplicity, we do not explicitly show the scale $\mu$ in $\langle\xi^n\rangle_{2;V}^{\perp}$.

To derive the sum rules for the leading-twist transverse DA $\xi$-moments $\langle\xi^n\rangle_{2;V}^{\perp}$, we consider the following two-point correlation function (correlator) composed of the corresponding local tensor currents,
\begin{align}\label{eq:correlator}
\Pi_{2;V}(z,q) &= i\int d^{4}x e^{iq\cdot x} \langle0|T\{J_\mu^n(x), J^{0\mu\dagger}(0)\}|0\rangle \nonumber\\
&= -2(z\cdot q)^{n+2} I_{2;V}(q^{2}),
\end{align}
with the interpolating currents
\begin{align}
&J_\mu^n(x) = \bar{q}_2(x) \sigma_{\mu\nu} z^{\nu} (iz\cdot\tensor{D})^{n}  q_1(x), \nonumber\\
&J^{0\mu\dagger}(0) = \bar{q}_1(0) \sigma^{\mu\beta} z_{\beta}q_2(0).
\end{align}
In the physical region, one can insert a complete set of hadronic states with the same quantum numbers as the vector meson into the correlator~\eqref{eq:correlator}, and isolate the pole contribution of the lowest-lying vector meson. Together with the local matrix-element definition of the $\xi$-moments, i.e., Eq.~\eqref{eq:xin_def1}, and approximating the contributions of higher resonances and continuum states to the hadron spectral density above the effective continuum threshold $s_V$, the hadronic representation of $I_{2;V}(q^{2})$ can be written as,
\begin{align}
\mathrm{Im}I^{\mathrm{had}}_{2;V}(s) &= \pi\delta(s - m_V^2)\langle\xi^{n}\rangle^{\bot}_{2;V} \langle\xi^{0}\rangle^{\bot}_{2;V}(f_{V}^{\bot})^2\nonumber\\
&+ \mathrm{Im} I_{2;V}^\mathrm{pert}(s)\theta(s - s_V),
\end{align}
where, $m_V$ denote the vector meson mass.

On the other hand, in the deep Euclidean region $(q^2 \ll 0)$, the correlator is dominated by short-distance contributions. Therefore, one can perform the operator product expansion (OPE) on the correlator~\eqref{eq:correlator} based on the Gell-Mann-Low formula. In the framework of the BFT, the quark and gluon fields are decomposed into the corresponding background fields and quantum fluctuations. By applying Wick theorem and Feynman rules of BFT~\cite{Zhong:2014jla}, the quantum fields are calculated perturbatively to obtained the Wilson coefficients, while the background fields combined with the vacuum states (i.e., the vacuum matrix elements) are parameterized into the nonperturbative vacuum condensates with different dimensions. More details for the quark propagator in the background field, vacuum matrix element formula and the OPE calculation can be found in our previous works~\cite{Luo:2026dpg, Zhong:2014jla}.

By matching the hadronic representation of $I_{2;V}(q^{2})$ in the physical region with its OPE in the deep Euclidean region with the dispersion relation after Borel transformation,
\begin{equation}\begin{aligned}
\frac{1}{\pi}\frac{1}{M^2}\int dse^{-s/M^2}\mathrm{Im}I_{2;V}^{\mathrm{had}}(s)=\hat{\mathcal{B}}_{M^2}I_{2;V}^{\mathrm{QCD}}(q^2),
\end{aligned}\end{equation}
where $M^2$ is Borel parameter, $\hat{\mathcal{B}}_{M^2}$ is Borel transformation operator,
\begin{equation}
\hat{\mathcal{B}}_{M^2}=\lim_{
\begin{array}
{l}-q^2,n\to\infty \\
-q^2/n=M^2
\end{array}}\frac{1}{(n-1)!}(-q^2)^n\left(-\frac{d}{d(-q^2)}\right)^n,
\end{equation}
one can get the following sum rules for the leading-twist transverse DA $\xi$-moments of the $\rho$, $K^\ast$ and $\phi$ mesons,
\begin{widetext}
\begin{align}
&\frac{\langle \xi^n \rangle^{\bot}_{2;V}  \langle \xi^0 \rangle^{\bot}_{2;V} f_V^{\bot2}} {M^2e^{m_V^2/M^2}}
= \frac{1}{\pi} \frac{1}{M^2} \int_{(m_1 + m_2)^2}^{s_V} ds e^{-s/M^2} \mathrm{Im} I^\mathrm{pert}_{2;V}(s) + \frac{m_1 \langle \bar{q}_2 q_2 \rangle}{(M^2)^2} \left( 1 - \frac{m_2^2}{M^2} \right) + \frac{(-1)^n m_2 \langle \bar{q}_1q_1 \rangle}{(M^2)^2} \left( 1 - \frac{m_1^2}{M^2}  \right)
\nonumber
\\
&+ \frac{2(-1)^n \langle g_s \bar{q}_1q_1 \rangle^2}{81(M^2)^3} \left[ 2(n - 2) - \frac{m_1^2}{M^2} (2 n - 5) \right]+ \frac{2\langle g_s \bar{q}_2 q_2 \rangle^2}{81(M^2)^3} \left[ 2(n - 2) - \frac{m_2^2}{M^2} (2 n - 5) \right]+\frac{(-1)^n m_2\langle g_s \bar{q}_1 \sigma T G q_1 \rangle}{3(M^2)^3}
\nonumber
\\
&
 \times\left[  \frac{m_1^2  (2 n + 1)}{2 M^2} - (n + 1) \right]+ \frac{m_1\langle g_s \bar{q}_2 \sigma T G q_2 \rangle}{3(M^2)^3} \left[\frac{ m_2^2 (2 n + 1)}{2 M^2}- (n + 1) \right]-\frac{1+(-1)^n }{24\pi(n+1)}\frac{\langle \alpha_sG^2\rangle}{(M^2)^2}-\frac{1+(-1)^n}{192 \pi^2}
\nonumber
\\
&
\times\frac{\langle g_s^3fG^3\rangle}{(M^2)^3}\bigg[n\theta (n-1)+1\bigg]+\frac{[1+(-1)^n] \langle g_s^2\bar{q}q\rangle^2}{5832 \pi^2}\frac{2+\kappa^2}{(M^2)^3} \bigg\{\Big[\psi(n+1)-\ln\frac{M^2}{\mu^2}+2\gamma_E\Big] \Big[612 n \theta (n-1)+120\Big]
\nonumber\\
&
+\theta (n-2)\Big[51 (6 n+1) \psi_3(n)-\frac{306(n+1)^2}{n}\Big]+\theta(n-1)\Big[-966 n-9\psi_4(n)+\frac{204}{n}\Big]-1096+\frac{12 m_{1} m_{2}}{ M^2}\bigg\}
\nonumber\\
&
+\hat{I}_{\langle G^2\rangle}(M^2)+\hat{I}_{\langle G^{3} \rangle}(M^{2})+\hat{I}_{\langle q^{4}\rangle}(M^{2}),
\label{eq:xinxi0}
\end{align}
with
\begin{align}
\mathrm{Im} I^\mathrm{pert}_{2;V}(s) &= \frac{3}{8\pi}\frac{1}{(n+1)(n+3)} \left\{ \left(\frac{-m_1^2+m_2^2+\bar{s} \nu}{s} \right)^{n+1} \left[~2(n+1)\, \frac{s^2-(m_1^2-m_2^2-\bar s\nu)^2}{4s^2}+1~\right] \right. \nonumber \\
&\left. - \left( \frac{-m_1^2+m_2^2-\bar{s}\nu}{s} \right)^{n+1} \left[ \frac{s^2-(m_1^2-m_2^2+\bar{s}\nu)^2}{4s^2}
 2(n+1)+1 \right] \right\},
\end{align}
\end{widetext}
where $\theta(n)$ is step-function, $\psi(n)$ is the Spence-function, $m_{1(2)}$ is the mass of the $q_{1(2)}$ quark, and $\gamma_E$ is is Euler constant, $\nu=\sqrt{1-4m_1m_2/\bar{s}}$, $\bar s=s-(m_1-m_2)^2$, the explicit expressions for $\psi_{3(4)}$ is given in Appendix~\ref{App}. In Eq.~(\ref{eq:xinxi0}), $\langle\bar q_{1(2)}q_{1(2)}\rangle$, $\langle g_s\bar q_{1(2)}\sigma TGq_{1(2)}\rangle$, and $\langle g_s\bar q_{1(2)}q_{1(2)}\rangle^2$ denote the quark condensate, quark-gluon mixed condensate, and four-quark condensate, respectively. $\hat I^{m^2}_{\langle G^2\rangle}(M^2)$, $\hat I^{m^2}_{\langle G^3\rangle}(M^2)$, and $\hat I^{m^2}_{\langle q^4\rangle}(M^2)$ denote the \(\mathcal{O}(m^2)\) quark-mass corrections to the double-gluon condensate,  triple-gluon condensate, and four-quark condensate contributions, respectively. Their explicit expressions are given in Appendix~\ref{App}.

By taking $n = 0$ in Eq.~\eqref{eq:xinxi0}, the sum rule of the zeroth $\xi$ moment $\left( \langle \xi^0 \rangle^\perp_{2;V} \right)^2$ can be obtained, and which is obviously dependent on Borel parameter $M^2$. To eliminate the impact caused by this and obtain more accurate $n$th $\xi$ moment, we adopt the following improved sum rule formula for $\langle \xi^n \rangle^\perp_{2;V}$ as suggested in Ref.~\cite{Zhong:2021epq},
\begin{equation}\label{eq:xin}
\langle\xi^{n}\rangle^\perp_{2;V} = \frac{\langle\xi^{n}\rangle^{\bot}_{2;V}\times\langle\xi^{0}\rangle^{\bot}
_{2;V}|_{\mathrm{from~Eq.~(\ref{eq:xinxi0})}}}{\sqrt{(\langle\xi^{0}\rangle^{\bot}_{2;V})^{2}}|_{\mathrm{from~Eq.
~(\ref{eq:xinxi0})~by~n=0}}}.
\end{equation}
Usually, the DA $\phi_{2;V}^\perp(x,\mu)$ can be written as a Gegenbauer series expansion,
\begin{align}
\phi_{2;V}^{\perp}(x,\mu) = 6x(1-x) \left[ 1 + \sum_{n=1}^{\infty} a_{2;V}^{\perp;n}(\mu) C_n^{3/2}(2x-1) \right],
\label{eq:DA_gegenbauer}
\end{align}
where $C_n^{3/2}(2x-1)$ is the $n$th order Gegenbauer polynomial, the coefficient $a_{2;V}^{\perp;n}(\mu)$ is the Gegenbauer moment. Substituting Eq.~\eqref{eq:DA_gegenbauer} into Eq.~\eqref{eq:xin_def2}, one can obtain the linear formula between $\langle\xi^{n}\rangle^\perp_{2;V}$ and $a_{2;V}^{\perp;n}(\mu)$. Thus, the Gegenbauer moment $a_{2;V}^{\perp;n}(\mu)$ and then the behavior of $\phi_{2;V}^{\perp}(x,\mu)$ (usually described by the TF of Eq.~\eqref{eq:DA_gegenbauer}) can be determined with the help of the value of $\langle\xi^{n}\rangle^\perp_{2;V}$. This is the traditional idea of studying DA using QCD SRs. However, the coefficients in those linear formula increase rapidly with the order. This significantly amplifies the uncertainties of the input $\xi$-moments and reduces the reliability of the higher-order Gegenbauer moments. In this work, following the treatment adopted in Ref.~\cite{Zhong:2021epq}, we use the values of $\langle\xi^n\rangle_{2;V}^{\perp}$ from Eq.~\eqref{eq:xin} directly as fitting parameters to determine the parameters of the phenomenological models and then the behavior of $\phi_{2;V}^{\perp}(x,\mu)$ through the least squares method. We choose the normalized power-law parameterization form (PLP model, mark with superscript ``$\rm I$'') to describe the behavior of the vector meson leading-twist transverse DA $\phi_{2;V}^\perp(x,\mu)$,
\begin{align}
\phi_{2;V}^{\perp;\mathrm{I}}(x,\mu) &= \frac{\Gamma \left[ \alpha + \beta + 2 \right]} {\Gamma \left[ \alpha + 1 \right] \Gamma \left[ \beta + 1 \right]} x^\beta (1-x)^\alpha,
\label{eq:DA_PLP}
\end{align}
where, $\alpha$ and $\beta$ are the model parameters, and they determine the DA shape and depend on the scale $\mu$. Due to the isospin symmetry, $\alpha = \beta$ for the $\rho$ and $\phi$ mesons. Based on the least squares method, these two model parameters can be determined by minimizing the likelihood function,
\begin{equation}
\chi^2(\theta) = \sum_{i=1}^{N} \frac{(y_i - \mu(x_i,\theta))^2}{\sigma_i^2},
\label{eq:chi2}
\end{equation}
where, $\mu(x_i,\theta)$ ($x_i\to n$) denotes the $\xi$ moment calculated by combining Eq.~\eqref{eq:xin_def2} and Eq.~\eqref{eq:DA_PLP}. The fitting parameters $\theta = (\alpha, \beta)$. The quantities $y_i$ and $\sigma_i$ denote the central value and error, respectively, of $\langle\xi^n\rangle_{2;V}^\perp$ calculated from Eq.~\eqref{eq:xin}. The probability density function is defined as $f(y; n_d) = 1/[\Gamma(n_d/2)2^{n_d/2}] y^{n_d/2-1}e^{-y/2}$ with the degrees of freedom $n_d$, and further the goodness of fit corresponding to the minimum likelihood function $\chi^2_{\rm min}$ is defined as the following probability,
\begin{align}
P_{\chi_{\min}^2}=\int_{\chi_{\min}^2}^{\infty}f(y;n_d)\,{\rm d}y.
\end{align}
The probability $P_{\chi_{\min}^2}$ is used to assess the quality of fitting. As discussed in Ref.~\cite{Luo:2026dpg}, all the $\xi$-moments are calculated using the same set of input parameters, including the quark masses, vector meson masses, decay constants, vacuum condensates, and continuum thresholds. Therefore, correlations may exist among the uncertainties of $\xi$ moments with different orders. In the present analysis, these $\xi$ moments are approximately treated as independent fitting samples. This treatment may overestimate the effective number of independent constraints. Therefore, $P_{\chi_{\min}^2}$ is used only as a qualitative criterion for evaluating the fitted results and should not be regarded as a strict statistical measure. This approximation is adequate for the purpose of the present analysis.

We also introduce two other commonly used phenomenological models for cross-comparison. This allows us to test the dependence of the fit results on the model assumptions. One of them is the truncated form of the Gegenbauer series with $\{C_n^{3/2}\}$ basis (TF model, mark with superscript ``$\rm II$'')\cite{Ball:1996tb},
\begin{align}
\phi_{2;V}^{\perp;\mathrm{II}}(x,\mu) = 6x(1-x) \left[ 1 + \sum_{n=1}^N a_{2;V}^{\perp; n}(\mu) C_n^{3/2}(2x-1) \right].
\label{eq:DA_TF}
\end{align}
When used for fitting, the Gegenbauer coefficient is selected as the fitting parameters, i.e., $\theta = (a_{2;V}^{\perp; n})$. More specifically, we retain the terms with $n=2, 4$ in Eq.~\eqref{eq:DA_TF} and $\theta = (a_{2;\rho(\phi)}^{\perp; 2}, a_{2;\rho(\phi)}^{\perp; 4})$ for the $\rho (\phi)$ meson because of the odd-order coefficients vanish due to isospin symmetry, while we retain the terms with $n=1, 2$ in Eq.~\eqref{eq:DA_TF} for the $K^\ast$ meson and $\theta = (a_{2;K^\ast}^{\perp; 1}, a_{2;K^\ast}^{\perp; 2})$. The other model is the truncated form of the Gegenbauer series with $\{C_n^{\hat{\alpha}}\}$ basis (mark with superscript ``$\rm III$'') used in Refs.~\cite{Chang:2013pq,Gao:2014bca},
\begin{align}
\phi^{\bot;\rm{III}}_{2;V}(x,\mu) = \mathcal{N}[x(1-x)]^{\alpha\_} \big[1 + \hat a_j(\mu) C_j^{\hat\alpha}(2x-1)
\big],
\label{eq:DA_DSE}
\end{align}
where $\alpha\_ = \hat \alpha - 1/2$, $\mathcal{N} = \Gamma(2\hat \alpha + 1) /[\Gamma(\hat \alpha + 1/2)]^2$ is the normalization constant. When used for fitting, the model parameters are taken as $\theta = (\hat\alpha, \hat a_j)$ with $j = 2$ for the $\rho$ and $\phi$ mesons and $j = 1$ for the $K^\ast$.

\section{Numerical Analysis}\label{Sec.III}
\subsection{$\xi$-moments $\langle\xi^n\rangle_{2;V}^\perp$ and behaviors of the leading-twist transverse DAs $\phi_{2;V}^\perp(x,\mu)$}
In our numerical computation, the masses of the $\rho, K^*$ and $\phi$ mesons are set to be $m_{\rho}=775.26\pm0.23~\rm{MeV}$, $m_{K^\ast}=891.88\pm0.23~\rm{MeV}$ and $m_{\phi}=1019.460\pm0.016~\rm{MeV}$, respectively. The quark masses $m_u (2~{\rm GeV}) = 2.16 \pm 0.07~\rm{MeV}$, $m_d  (2~{\rm GeV}) = 4.70 \pm 0.07~\rm{MeV}$, and $m_s  (2~{\rm GeV}) = 93.5 \pm 0.8~\rm{MeV}$ from PDG \cite{ParticleDataGroup:2026mpi}. In addition, the decay constants $f^{\bot}_{\rho}(2~\rm{GeV})=159\pm8~\rm{MeV}$ ~\cite{Jansen:2009hr}, $f^{\bot}_{K^*} (1~\rm{GeV}) = 170\pm10~\rm{MeV}$~\cite{Ball:2004rg} and $f^{\bot}_{\phi}(2~\rm{GeV}) = 177\pm2~\rm{MeV}$ ~\cite{Becirevic:2003pn}. The scale evolution relations for light quark masses and vacuum condensates read~\cite{Yang:1993bp, Hwang:1994vp, Lu:2006fr, Zhang:2021wnv},
\begin{align}
&{m}_{q(s)}(\mu)={m}_{q(s)}(\mu_{0})\left[\frac{\alpha_{s}(\mu_{0})}{\alpha_{s}(\mu)}\right]^{-4/\beta_{0}}, \nonumber\\
&\bar{m}_{c}(\mu)=\bar{m}_{c}(\bar{m}_{c})\left[\frac{\alpha_{s}(\mu_{0})}{\alpha_{s}(\mu)}\right]^{-4/\beta_{0}},
\nonumber\\
&\langle \bar{q}q\rangle(\mu)=\langle\bar{q}q\rangle(\mu_{0})\left[\frac{\alpha_{s} (\mu_{0})}{\alpha_{s} (\mu)}\right]^{4/\beta_{0}}, \nonumber\\
&\langle g_{s}\bar{q}q\rangle^{2}(\mu)=\langle g_{s}\bar{q}q\rangle^{2}(\mu_0)\left[\frac{\alpha_{s} (\mu_{0})}{\alpha_{s} (\mu)}\right]^{4/\beta_{0}}, \nonumber\\
&\langle g_{s}\bar{q}\sigma TGq\rangle(\mu)=\langle g_{s}\bar{q}\sigma TGq\rangle(\mu_{0})\left[\frac {\alpha_{s}(\mu_{0})}{\alpha_{s}(\mu)}\right]^{-2/(3\beta_{0})}, \nonumber\\
&\langle g_{s}^{2}\bar{q}q\rangle^{2}(\mu)=\langle g_{s}^{2}\bar{q}q\rangle^{2}(\mu_{0}), \nonumber\\
&\langle\alpha_{s}G^{2}\rangle(\mu)=\langle\alpha_{s}G^{2}\rangle(\mu_{0}), \nonumber\\
&\langle g_{s}^{3}fG^{3}\rangle(\mu)=\langle g_{s}^{3}fG^{3}\rangle(\mu_{0}),
\end{align}
\begin{table}[htbp]
  \centering
  \caption{Values of various vacuum condensates at $\mu=2~\rm{GeV}$.}
  \label{tab:condensates}
  \renewcommand{\arraystretch}{1.42}
  \begin{tabular}{lcc}
    \hline\hline
    Parameter & Value \\
    \hline
    $\langle\bar q q\rangle$
    & $\left(-2.417^{+0.227}_{-0.114}\right)
    \times 10^{-2}\,\mathrm{GeV}^{3}$ \\

    $\langle g_s\bar q\sigma T Gq\rangle$
    & $\left(-1.934^{+0.188}_{-0.103}\right)
    \times 10^{-2}\,\mathrm{GeV}^{5}$ \\

    $\langle g_s\bar s\sigma T Gs\rangle$
    & $\kappa\langle g_s\bar q\sigma T Gq\rangle$ \\

    $\langle g_s\bar q q\rangle^2$
    & $\left(2.082^{+0.734}_{-0.697}\right)
    \times 10^{-3}\,\mathrm{GeV}^{6}$ \\

    $\langle g_s^2\bar q q\rangle^2$
    & $\left(7.420^{+2.614}_{-2.483}\right)
    \times 10^{-3}\,\mathrm{GeV}^{6}$ \\

    $\langle\alpha_s G^2\rangle$
    & $(0.038\pm0.011)\,\mathrm{GeV}^{4}$ \\

    $\langle g_s^3 fG^3\rangle$
    & $0.045\,\mathrm{GeV}^{6}$ \\

    $\langle\bar s s\rangle$
    & $\kappa\langle\bar q q\rangle$ \\
    \hline\hline
  \end{tabular}
\end{table}
\begin{figure*}
\begin{tabular}{ll}
        \includegraphics[width=0.45\textwidth]{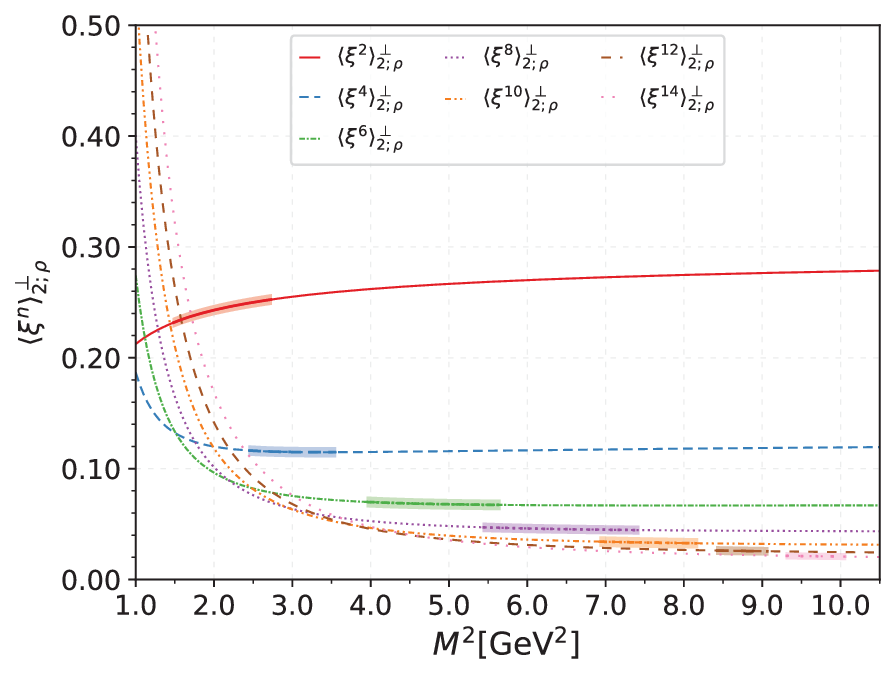}
        \hspace{1em}
         \includegraphics[width=0.45\textwidth]{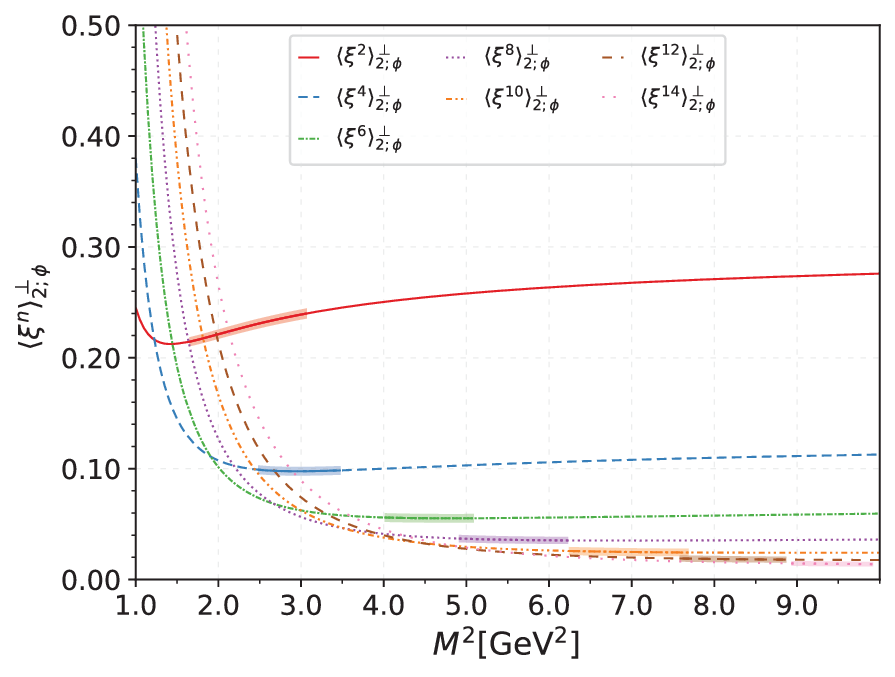}
          \\
           \includegraphics[width=0.45\textwidth]{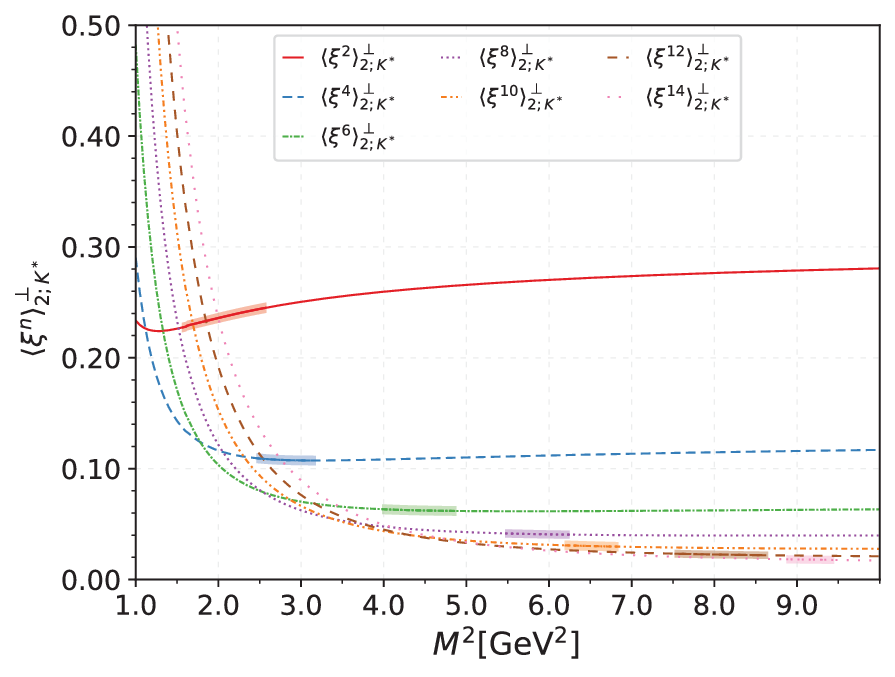}
           \hspace{1em}
         \includegraphics[width=0.465\textwidth]{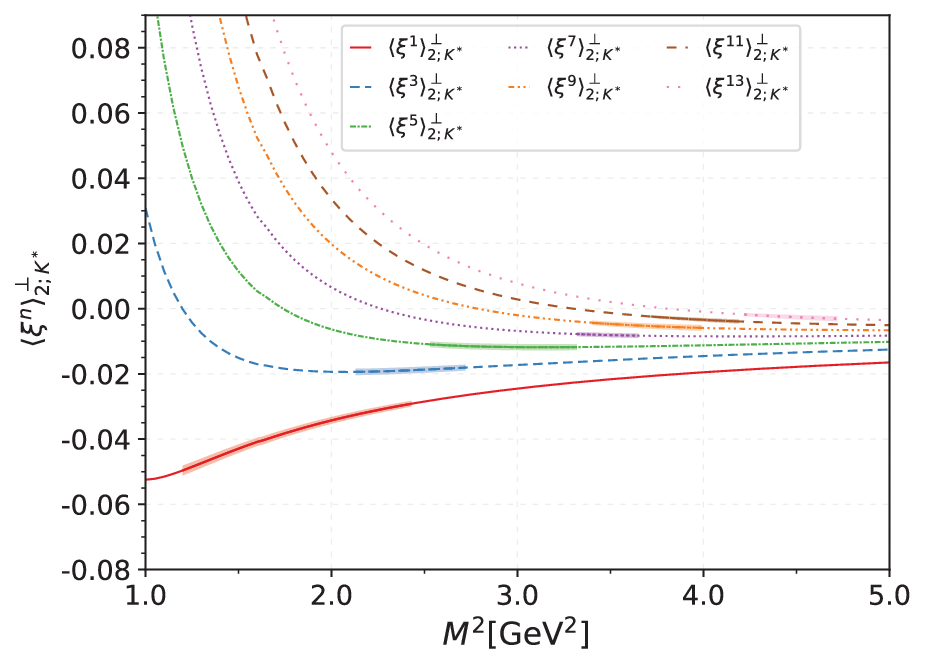}
\end{tabular}
\caption{$\xi$ moments $\langle\xi^{n}\rangle^{\perp}_{2;V}~(n = 1,\cdots,14)$ with $V = \rho, K^\ast$ and $\phi$ versus the Borel parameter $M^2$. The shaded bands indicate the corresponding Borel windows.}
\label{fig:xin}
\end{figure*}
where $\beta_0=(33-2n_f)/3$ and $n_f$ represents the number of flavors involved. The values of the vacuum condensate parameters~\cite{Zhong:2021epq} entering Eq.~(\ref{eq:xin}) were given in Table~\ref{tab:condensates}. In which, the ratio $\kappa = 0.74\pm0.03$~\cite{Narison:2014wqa}, $\langle g_s\bar q\sigma T Gq\rangle = m_0^2\langle\bar q q\rangle$ with $m_0^2 = 0.80\pm0.02~\rm{GeV}^2$~\cite{Belyaev:1982sa}. We take the continuum thresholds as $s_{\rho}=1.9\rm~GeV^2$, $s_{K^\ast}=2.0\rm ~GeV^2$, $s_{\phi}=2.5\rm ~GeV^2$ by imposing the zeroth $\xi$ moment normalization condition $\langle\xi^0\rangle^{\bot}_{2;V} = 1$ on Eq.~(\ref{eq:xinxi0}) and examining the corresponding Borel stability as suggested in Ref.~\cite{Zhong:2021epq}.

Then, the $\xi$ moments $\langle\xi^n\rangle_{2;V}^\perp$ in Eq.~\eqref{eq:xin} depend only on the Borel parameter $M^2$. The $\langle\xi^{n}\rangle^{\perp}_{2;V}~(V = \rho, K^\ast, \phi)$ up to $n = 14$ versus the Borel parameter $M^2$ are shown in Fig.~\ref{fig:xin}, where all the inputs are taken to be their central values. Suitable Borel windows should therefore be determined to extract the values of the corresponding $\langle\xi^n\rangle_{2;V}^\perp$. The Borel windows are usually chosen by requiring good stability of the sum rules with respect to $M^2$, and that the continuum state and dimension-six condensate contributions should be sufficiently suppressed. Specifically, the continuum state contributions are required to be below $45\%$ for $\langle\xi^n\rangle_{2;V}^\perp~(n\leq 8)$ and $60\%$ for $\langle\xi^n\rangle_{2;V}^\perp~(n > 8)$, while the dimension-six condensate contributions are required to be less than $5\%$ for $\langle\xi^n\rangle_{2;V}^\perp~(n\leq 6)$ and $8\%$ for $\langle\xi^n\rangle_{2;V}^\perp~(n > 6)$. The Borel windows determined from these criteria are represented by the shaded regions in Fig.~\ref{fig:xin}.

\begin{table*}[t]
\centering
\renewcommand{\arraystretch}{1}
\footnotesize
\caption{Our predictions for the first seven nonzero $\xi$-moments $\langle \xi^n \rangle^{\bot}_{2;V}(n=2,\cdots,14)$ and the second Gegenbauer moment $a^{\bot;2}_{2;V}$ with $V = \rho, \phi$, compared to other theoretical predictions.}

\resizebox{\textwidth}{!}{%
\begin{tabular}{@{}lccccccccc@{}}
\hline\hline
& $\mu[\rm{GeV}]$
& $\langle\xi^2\rangle^{\bot}_{2;\rho}$
& $\langle\xi^4\rangle^{\bot}_{2;\rho}$
& $\langle\xi^6\rangle^{\bot}_{2;\rho}$
& $\langle\xi^8\rangle^{\bot}_{2;\rho}$
& $\langle\xi^{10}\rangle^{\bot}_{2;\rho}$
& $\langle\xi^{12}\rangle^{\bot}_{2;\rho}$
& $\langle\xi^{14}\rangle^{\bot}_{2;\rho}$
& $a^{2;\bot}_{2;\rho}$\\
\hline
This work  &1         & $0.248^{+0.019}_{-0.018}$      &$0.122^{+0.009}_{-0.008}$   & $0.075^{+0.007}_{-0.006}$  &$0.051^{+0.006}_{-0.005}$ &$0.039^{+0.005}_{-0.005}$   &$0.031^{+0.005}_{-0.004}$ &$0.026^{+0.004}_{-0.004}$ &$0.139^{+0.055}_{-0.052}$\\[1pt]
This work  &2         & $0.238^{+0.015}_{-0.014}$      &$0.114^{+0.006}_{-0.006}$   & $0.069^{+0.005}_{-0.004}$  &$0.047^{+0.004}_{-0.003}$  &$0.035^{+0.003}_{-0.003}$  &$0.027^{+0.003}_{-0.003}$   &$0.022^{+0.002}_{-0.002}$ &$0.111^{+0.044}_{-0.042}$\\[1pt]
LQCD~\cite{Braun:2016wnx,Hua:2020gnw}
& 2 & $0.235(8)$ & $\cdots$ & $\cdots$ & $\cdots$ & $\cdots$ & $\cdots$ & $\cdots$ & $0.101(22)$\\[1pt]

QCD SRs~\cite{Ball:2007zt}
& 1 & $0.248(21)$ & $\cdots$ & $\cdots$ & $\cdots$ & $\cdots$ & $\cdots$ & $\cdots$ & $0.14(6)$\\[1pt]

DSE~\cite{Gao:2014bca}
& 2 & $0.25$ & $0.13$ & $0.079$ & $0.055$ & $0.042$ & $\cdots$ & $\cdots$ & $\cdots$\\[1pt]

DSE~\cite{Xu:2025hjf}
& 2 & $0.236$ & $\cdots$ & $\cdots$ & $\cdots$ & $\cdots$ & $\cdots$ & $\cdots$ & $\cdots$\\[1pt]

BSWF~\cite{Serna:2022yfp}
& 2 & $0.250$ & $0.127$ & $0.081$ & $0.044$ & $\cdots$ & $\cdots$ & $\cdots$
& $\cdots$\\[1pt]

HERA~\cite{Forshaw:2010py,Forshaw:2012im}
& 2 & $0.260$ & $0.130$ & $0.079$ & $0.054$ & $\cdots$ & $\cdots$ & $\cdots$
& $\cdots$\\[1pt]

LFQM~\cite{Arifi:2025olq}
& 1 & $0.202$ & $0.084$ & $0.044$ & $\cdots$ & $\cdots$ & $\cdots$ & $\cdots$ & $0.007$\\[1pt]

LFQM~\cite{Li:2026wad}
& 1
& $0.255^{+0.011}_{-0.012}$
& $0.120^{+0.009}_{-0.009}$
& $\cdots$ & $\cdots$ & $\cdots$ & $\cdots$ & $\cdots$
& $0.159^{+0.033}_{-0.034}$\\[1pt]

LFQM~\cite{Choi:2007yu}
& 1 & $0.22[0.20]$ & $0.10[0.09]$ & $0.06[0.04]$
& $\cdots$ & $\cdots$ & $\cdots$ & $\cdots$ & $0.06[0.007]$\\[1pt]

LFH~\cite{Gurjar:2024wpq}
& 1 & $0.25$ & $0.13$ & $0.079$ & $0.055$ & $0.042$ & $\cdots$ & $\cdots$ & $\cdots$\\[1pt]

LCQM~\cite{Ji:1992yf}
& 1 & $0.226$ & $0.101$ & $0.057$ & $\cdots$ & $\cdots$ & $\cdots$ & $\cdots$ & $\cdots$\\[1pt]

NC~\cite{Bakulev:1998pf}
& 1 & $0.325(10)$ & $\cdots$ & $\cdots$ & $\cdots$ & $\cdots$ & $\cdots$ & $\cdots$ & $\cdots$\\[1pt]

NC~\cite{Pimikov:2013usa}
& 1 & $0.107(11)$ & $0.022(2)$ & $\cdots$ & $\cdots$ & $\cdots$ & $\cdots$ & $\cdots$ & $\cdots$\\[1pt]

SNM~\cite{Gautam:2026ohc}
& 1 & $0.201$ & $0.085$ & $0.045$ & $0.028$ & $\cdots$ & $\cdots$ & $\cdots$ & $0.004$\\[1pt]

\hline\hline
& $\mu[\rm{GeV}]$
& $\langle\xi^2\rangle^{\bot}_{2;\phi}$
& $\langle\xi^4\rangle^{\bot}_{2;\phi}$
& $\langle\xi^6\rangle^{\bot}_{2;\phi}$
& $\langle\xi^8\rangle^{\bot}_{2;\phi}$
& $\langle\xi^{10}\rangle^{\bot}_{2;\phi}$
& $\langle\xi^{12}\rangle^{\bot}_{2;\phi}$
& $\langle\xi^{14}\rangle^{\bot}_{2;\phi}$
& $a^{2;\bot}_{2;\phi}$\\
\hline

This work
& 1
& $0.232^{+0.016}_{-0.016}$
& $0.101^{+0.007}_{-0.006}$
& $0.057^{+0.005}_{-0.004}$
& $0.038^{+0.005}_{-0.004}$
& $0.026^{+0.004}_{-0.004}$
& $0.019^{+0.004}_{-0.004}$
& $0.015^{+0.004}_{-0.003}$
& $0.092^{+0.047}_{-0.046}$\\[1pt]

This work
& 2
& $0.225^{+0.013}_{-0.012}$
& $0.098^{+0.005}_{-0.004}$
& $0.056^{+0.003}_{-0.003}$
& $0.036^{+0.003}_{-0.003}$
& $0.025^{+0.003}_{-0.002}$
& $0.018^{+0.002}_{-0.002}$
& $0.014^{+0.002}_{-0.002}$
& $0.074^{+0.038}_{-0.036}$\\[1pt]

QCD SRs~\cite{Ball:2007zt}
& 1 & $\cdots$ & $\cdots$ & $\cdots$ & $\cdots$ & $\cdots$ & $\cdots$ & $\cdots$ & $0.14(7)$\\[1pt]

BSWF~\cite{Serna:2022yfp}
& 2 & $0.182$ & $0.073$ & $0.039$ & $0.024$ & $\cdots$ & $\cdots$ & $\cdots$
& $\cdots$\\[1pt]

DSE~\cite{Gao:2014bca}
& 2 & $0.253$ & $0.127$ & $0.080$ & $0.056$ & $\cdots$ & $\cdots$ & $\cdots$ & $\cdots$\\[1pt]

\hline\hline
\end{tabular}%
}
\label{table:xin1}
\end{table*}

\begin{table*}[t]
\centering
\renewcommand{\arraystretch}{1}
\footnotesize
\caption{Our predictions for the first fourteenth $\xi$ moments $\langle\xi^n\rangle^{\bot}_{2;K^\ast}(n = 1, \cdots, 14)$ and the Gegenbauer moments $a^{\bot;1}_{2;K^\ast}$, $a^{\bot;2}_{2;K^\ast}$, compared to other theoretical predictions.}
\resizebox{\textwidth}{!}{%
\begin{tabular}{@{}lccccccccc@{}}
\hline\hline
&$\mu[\rm{GeV}]$  &$\langle\xi^2\rangle^{\bot}_{2;K^*}$  &$\langle\xi^4\rangle^{\bot}_{2;K^*}$   &$\langle\xi^6\rangle^{\bot}_{2;K^*}$    &$\langle\xi^8\rangle^{\bot}_{2;K^*}$ &$\langle\xi^{10}\rangle^{\bot}_{2;K^*}$  &$\langle\xi^{12}\rangle^{\bot}_{2;K^*}$ &$\langle\xi^{14}\rangle^{\bot}_{2;K^*}$  &$a^{2;\bot}_{2;K^*}$\\
\hline
This work$$  &1       & $0.241^{+0.020}_{-0.018}$   &$0.113^{+0.010}_{-0.009}$   &$0.067^{+0.007}_{-0.007}$   &$0.045^{+0.006}_{-0.005}$ &$0.034^{+0.006}_{-0.005}$ &$0.026^{+0.005}_{-0.005}$  &$0.021^{+0.004}_{-0.004}$ &$0.120^{+0.059}_{-0.054}$ \\[1pt]

This work$$  &1.4       & $0.236^{+0.018}_{-0.016}$   &$0.109^{+0.008}_{-0.007}$   &$0.064^{+0.006}_{-0.005}$   &$0.043^{+0.005}_{-0.004}$ &$0.032^{+0.005}_{-0.004}$ &$0.024^{+0.004}_{-0.004}$  &$0.020^{+0.004}_{-0.003}$ &$0.106^{+0.052}_{-0.047}$ \\[1pt]

This work$$  &2       & $0.233^{+0.016}_{-0.015}$   &$0.107^{+0.007}_{-0.006}$   &$0.063^{+0.005}_{-0.004}$   &$0.042^{+0.004}_{-0.003}$ &$0.031^{+0.004}_{-0.003}$  &$0.023^{+0.003}_{-0.003}$  &$0.019^{+0.003}_{-0.003}$ &$0.096^{+0.047}_{-0.043}$ \\[1pt]
LQCD~\cite{Braun:2016wnx,Hua:2020gnw}       &2         & $0.262(4)$       &$\cdots$  &$\cdots$    &$\cdots$                  & $\cdots$  &$\cdots$ &$\cdots$  &$\cdots$\\[1pt]
BSWF~\cite{Serna:2022yfp}       &2         & $0.298$      &$0.164$      & $0.109$   &$0.080$                       &$\cdots$  &$\cdots$   &$\cdots$      &$\cdots$\\[1pt]
QCD SRs~\cite{Ball:2007zt}    &1         & $0.234(27)$      &$\cdots$  &$\cdots$ &$\cdots$   & $\cdots$
&$\cdots$         &$\cdots$       &$0.10(8)$\\[1pt]
DSE~\cite{Xu:2025hjf}    &2          & $0.210$         &$\cdots$  &$\cdots$  &$\cdots$    & $\cdots$
&$\cdots$     &$\cdots$       &$\cdots$\\[1pt]
LFQM ~\cite{Choi:2007yu}     &1       &$0.20[0.18]$        &$0.08[0.07]$      &$0.04[0.04]$      &$\cdots$    &$\cdots$  &$\cdots$     &$\cdots$        &$-0.008[-0.05]$\\[1pt]
LFQM~\cite{Li:2026wad}     &1       &$0.229^{+0.004}_{-0.002}$              &$0.103^{+0.002}_{-0.004}$            &$\cdots$     &$\cdots$    &$\cdots$   &$\cdots$  &$\cdots$   &$0.086^{+0.010}_{-0.008}$\\[1pt]
\hline\hline
&$\mu[\rm{GeV}]$  &$\langle\xi^1\rangle^{\bot}_{2;K^*}$  &$\langle\xi^3\rangle^{\bot}_{2;K^*}$   &$\langle\xi^5\rangle^{\bot}_{2;K^*}$    &$\langle\xi^7\rangle^{\bot}_{2;K^*}$ &$\langle\xi^{9}\rangle^{\bot}_{2;K^*}$  &$\langle\xi^{11}\rangle^{\bot}_{2;K^*}$ &$\langle\xi^{13}\rangle^{\bot}_{2;K^*}$    &$a^{1;\bot}_{2;K^*}$\\\hline
This work$$  &1         &$-0.042^{+0.012}_{-0.012}$        &$-0.021^{+0.003}_{-0.002}$      &$-0.013^{+0.003}_{-0.003}$     &$-0.010^{+0.003}_{-0.002}$   &$-0.0060^{+0.0030}_{-0.0027}$    &$-0.0039^{+0.0029}_{-0.0026}$ &$-0.0027^{+0.0028}_{-0.0026}$    &$-0.070^{+0.020}_{-0.019}$\\[1pt]

This work$$  &1.4         &$-0.039^{+0.011}_{-0.011}$        &$-0.019^{+0.003}_{-0.002}$      &$-0.012^{+0.003}_{-0.002}$     &$-0.009^{+0.002}_{-0.002}$   &$-0.0054^{+0.0023}_{-0.0020}$    &$-0.0037^{+0.0021}_{-0.0020}$ &$-0.0025^{+0.0020}_{-0.0019}$    &$-0.065^{+0.019}_{-0.018}$\\[1pt]

This work$$  &2          &$-0.037^{+0.011}_{-0.010}$     &$-0.018^{+0.003}_{-0.002}$   &$-0.011^{+0.002}_{-0.002}$      &$-0.008^{+0.002}_{-0.001}$        &$-0.0051^{+0.0018}_{-0.0016}$    &$-0.0035^{+0.0018}_{-0.0015}$  &$-0.0024^{+0.0015}_{-0.0014}$ &$-0.061^{+0.018}_{-0.017}$\\[1pt]
LQCD~\cite{Braun:2016wnx,Hua:2020gnw}       &2         & $0.044(4)$      &$\cdots$   & $\cdots$  &$\cdots$  &$\cdots$  &$\cdots$ &$\cdots$  &$\cdots$\\[1pt]
QCD SRs~\cite{Ball:2007zt}    &1         & $\cdots$   &$\cdots$  &$\cdots$  &$\cdots$   & $\cdots$
&$\cdots$        &$\cdots$       &$0.04(3)$\\[1pt]
DSE~\cite{Xu:2025hjf}    &2          & $0.033$     &$\cdots$    & $\cdots$  &$\cdots$  &$\cdots$
&$\cdots$    &$\cdots$       &$\cdots$\\[1pt]
LFQM ~\cite{Choi:2007yu}     &1       &$0.06[0.08]$        &$0.03[0.04]$      &$0.02[0.02]$    &$\cdots$  &$\cdots$   &$\cdots$       &$\cdots$        &$0.10[0.14]$\\[1pt]
LFQM~\cite{Li:2026wad}     &1       &$0.132^{+0.022}_{-0.020}$              &$0.071^{+0.010}_{-0.009}$            &$\cdots$     &$\cdots$   &$\cdots$  &$\cdots$   &$\cdots$    &$0.220^{+0.036}_{-0.033}$\\[1pt]
\hline\hline
\end{tabular}}
\label{table:xin2}
\end{table*}

\begin{table}
 \renewcommand{\arraystretch}{1.5}
\caption{Optimal fitting model parameters and the corresponding minimal likelihood functions and goodness of fit for DA $\phi_{2;V}^\perp(x,\mu)~(V = \rho, K^\ast, \phi)$ at $\mu=2~{\rm GeV}$.}
\begin{tabular}{lcccccccccccccc}
\hline\hline
$\phi_{2;V}^{\bot;\rm{I}}$        &&$\mu[\rm GeV]$     &&$\alpha$     &&$\beta$   &&$\chi^2_{\rm{min}}/n_d$  &&$P_{\chi^2_{\rm{min}}}$      \\[1pt]
\hline
$\rho$    &&2     &&$0.612$      &&$\cdots$         &&0.063/6  &&$99.99\%$\\[1pt]
$K^*$     &&2     &&$0.772$      &&$0.658$     &&1.986/12   &&$99.94\%$ \\[1pt]
$\phi$    &&2     &&$0.841$       &&$\cdots$        &&1.831/6   &&$93.45\%$  \\[1pt]
\hline
$\phi_{2;\rho(\phi)}^{\bot;\rm{II}}$     && $\mu[\rm GeV]$     &&$a_{2;\rho(\phi)}^{\bot;2}$     &&$a_{2;\rho(\phi)}^{\bot;4}$   &&$\chi^2_{\rm{min}}/n_d$  &&$P_{\chi^2_{\rm{min}}}$      \\[1pt]
\hline
$\rho$    &&2     &&$0.098$      &&$0.059$         &&0.347/5  &&$99.67\%$\\[1pt]
$\phi$    &&2     &&$0.066$       &&$-0.017$        &&0.114/5   &&$99.98\%$  \\[1pt]
\hline
$\phi_{2;K^*}^{\bot;\rm{II}}$     && $\mu[\rm GeV]$     &&$a_{2;K^*}^{\bot;1}$     &&$a_{2;K^*}^{\bot;2}$   &&$\chi^2_{\rm{min}}/n_d$  &&$P_{\chi^2_{\rm{min}}}$      \\[1pt]
\hline
$K^*$     &&2     &&$-0.074$      &&$0.104$        &&2.319/12   &&$99.87\%$ \\[1pt]
\hline
$\phi_{2;\rho(\phi)}^{\bot;\rm{III}}$ && $\mu[\rm GeV]$     &&$\hat\alpha$     &&$\hat a_2$    &&$\chi^2_{\rm{min}}/n_d$  &&$P_{\chi^2_{\rm{min}}}$      \\[1pt]
\hline
$\rho$    &&2     &&$1.154$      &&$0.021$         &&0.123/5  &&$99.97\%$\\[1pt]
$\phi$    &&2     &&$1.647$       &&$0.090$        &&0.131/5   &&$99.96\%$  \\[1pt]
\hline
$\phi_{2;K^*}^{\bot;\rm{III}}$&& $\mu[\rm GeV]$     &&$\hat\alpha$     &&$\hat a_1$    &&$\chi^2_{\rm{min}}/n_d$  &&$P_{\chi^2_{\rm{min}}}$      \\[1pt]
\hline
$K^*$     &&2     &&$1.203$      &&$-0.071$        &&0.927/12   &&$99.99\%$ \\[1pt]
\hline\hline
\end{tabular}\label{table:fit1}
\end{table}

By taking the aquare average of the uncertainty caused by all inputs such as the meson masses and decay constants, quark masses, varies vacuum condensates, and the Borel parameter $M^2$, etc., the values of the vector meson leading-twist transverse DA $\xi$ moments $\langle\xi^{n}\rangle^{\perp}_{2;V}~(V = \rho, K^\ast, \phi)$ up to $n = 14$ at scale $\mu = 1,~2~\rm GeV$ are obtained and exhibited in Tables~\ref{table:xin1} and~\ref{table:xin2}, respectively. In Tables~\ref{table:xin1} and~\ref{table:xin2}, we also exhibited the lowest order Gegenbauer moments $a_{2;V}^{\perp;1}$ and $a_{2;V}^{\perp;2}$ calculated with $a_{2;V}^{\perp;1} = \frac{5}{3} \left\langle \xi^1 \right\rangle_{2;V}^{\perp}$ and $a_{2;V}^{\perp;2} = \frac{35}{12} \left\langle \xi^2 \right\rangle_{2;V}^{\perp} - \frac{7}{12}$. In addition, the odd $\xi$ moments for $\rho$ and $\phi$ vanish due to the isospin symmetry, while the $SU_f(3)$ flavor symmetry breaking leads to nonzero odd $\xi$ moments for $K^\ast$. The predictions from other theoretical approaches such as, the LQCD~\cite{Braun:2016wnx, Hua:2020gnw}, QCD SRs~\cite{Ball:2007zt}, DSE~\cite{Gao:2014bca, Xu:2025hjf}, BSWF~\cite{Serna:2022yfp}, HERA~\cite{Forshaw:2010py, Forshaw:2012im}, LFQM~\cite{Arifi:2025olq, Li:2026wad,Choi:2007yu}, LFH~\cite{Gurjar:2024wpq}, LCQM~\cite{Ji:1992yf}, NC~\cite{Bakulev:1998pf, Pimikov:2013usa}, and SNM~\cite{Gautam:2026ohc}, etc., at the corresponding scales are also listed in the Tables~\ref{table:xin1} and~\ref{table:xin2} for comparison. One can find that, the central value of our $\langle\xi^2\rangle_{2;\rho}^{\perp}$ at $\mu=2~{\rm GeV}$ is close to the LQCD~\cite{Braun:2016wnx, Hua:2020gnw} and DSE~\cite{Xu:2025hjf} results. The corresponding values in the literatures are $\langle\xi^2\rangle_{2;\rho}^{\perp} = 0.235$ and $0.236$, respectively. At $\mu=1~{\rm GeV}$, our results for the $\langle\xi^2\rangle_{2;\rho}^{\perp}$ and $\langle\xi^4\rangle_{2;\rho}^{\perp}$ are also in good agreement with the LFQM~\cite{Li:2026wad} and LFH~\cite{Gurjar:2024wpq} predictions. Our values for $\langle\xi^2\rangle_{2;K^\ast}^{\perp}$ is consistent with the existing QCD SRs~\cite{Ball:2007zt} and LFQM~\cite{Li:2026wad} results within uncertainties.

\begin{figure*}[t]
\centering
\begin{tabular}{lll}
        \includegraphics[width=0.3\textwidth]{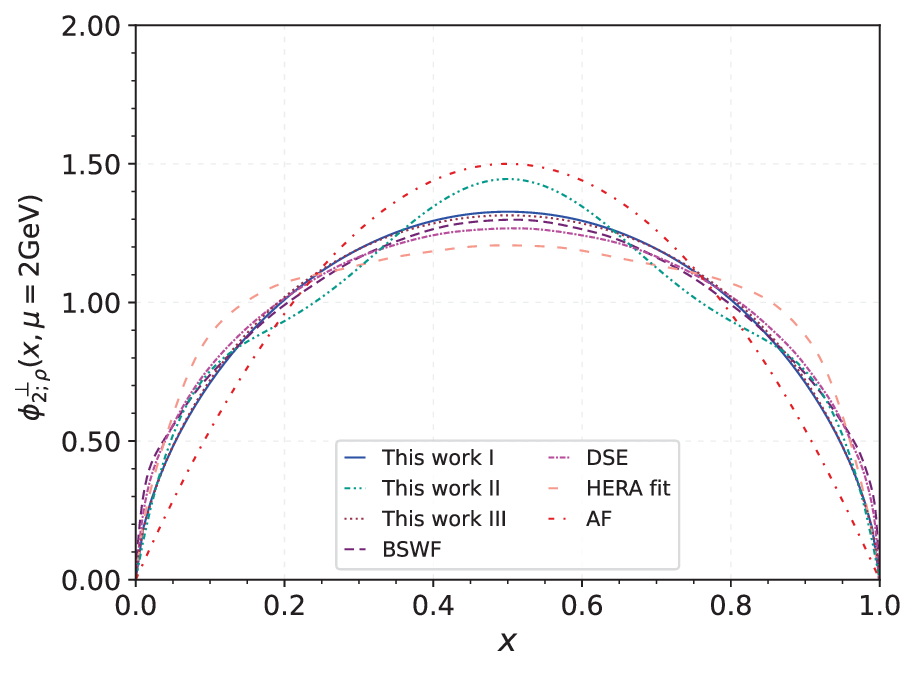}
         \hspace{0.5em}
         \includegraphics[width=0.3\textwidth]{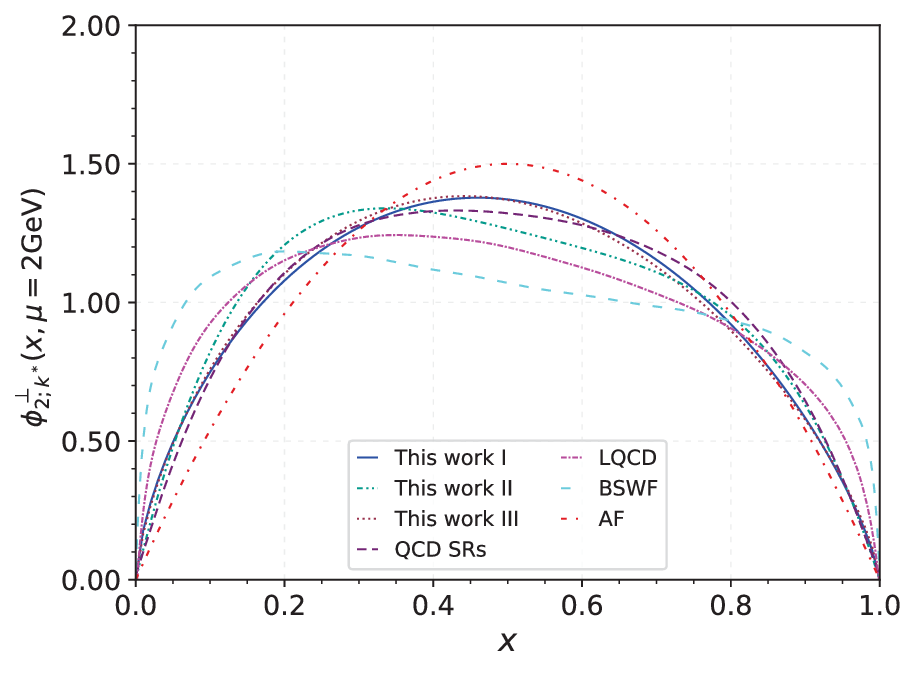}
         \hspace{0.5em}
           \includegraphics[width=0.3\textwidth]{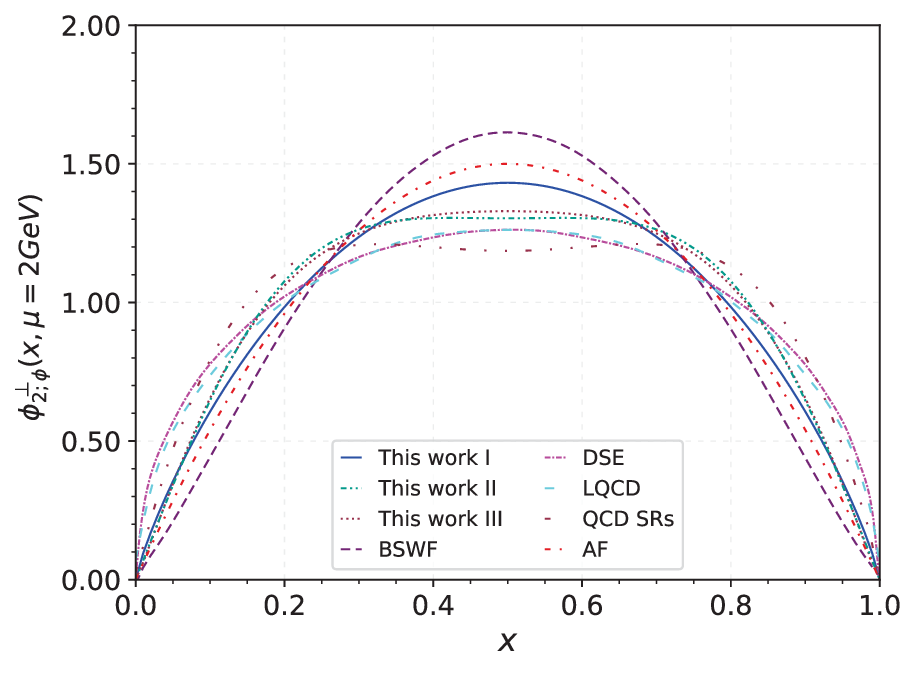}
\end{tabular}
\caption{Leading-twist transverse DAs of the $\rho$, $K^*$, and $\phi$ mesons at $\mu=2~{\rm GeV}$. For comparison, we also show the BSWF~\cite{Serna:2022yfp}, DSE~\cite{Gao:2014bca}, and HERA-fit~\cite{Forshaw:2010py} results for the $\rho$ meson, the BSWF~\cite{Serna:2022yfp}, QCD SRs~\cite{Ball:2007zt}, and LQCD~\cite{Hua:2020gnw} results for the $K^*$ meson, and the BSWF~\cite{Serna:2022yfp}, DSE~\cite{Gao:2014bca}, LQCD~\cite{Hua:2020gnw}, and QCD SRs~\cite{Ball:2007zt} results for the $\phi$ meson.}
\label{fig:DA1}
\end{figure*}

By fitting the values of $\langle\xi^n\rangle_{2;V}^\perp$ with $V = \rho, K^\ast, \phi$ listed in Tables~\ref{table:xin1} and \ref{table:xin2} with the least squares method, the parameters of the models $\phi_{2;V}^{\perp,{\rm I}}(x,\mu)$, $\phi_{2;V}^{\perp,{\rm II}}(x,\mu)$ and $\phi_{2;V}^{\perp,{\rm III}}(x,\mu)$ exhibited in Eqs.~\eqref{eq:DA_PLP}, \eqref{eq:DA_TF} and \eqref{eq:DA_DSE} can be determined, respectively. Those model parameter values together with the the corresponding minimal likelihood functions and goodness of fit are exhibited in Table~\ref{table:fit1}. Then the behaviors of the vector meson leading-twist transverse DAs described with models $\phi_{2;V}^{\perp,{\rm I}}(x,\mu)$, $\phi_{2;V}^{\perp,{\rm II}}(x,\mu)$ and $\phi_{2;V}^{\perp,{\rm III}}(x,\mu)$ can be obtained, and which are shown in Fig.~\ref{fig:DA1}. For comparison, the BSWF~\cite{Serna:2022yfp}, DSE~\cite{Gao:2014bca}, HERA-fit~\cite{Forshaw:2010py}, LQCD~\cite{Hua:2020gnw}, and QCD SRs~\cite{Ball:2007zt} predictions at $\mu=2~{\rm GeV}$ together with the asymptotic form $\phi_{2;V}^{\perp}(x, \mu\to\infty) = 6x(1-x)$ are also presented in Fig.~\ref{fig:DA1}.

Fig.~\ref{fig:DA1} shows that, under same constraints from the $\xi$-moments $\langle\xi^n\rangle_{2;V}^\perp$, the models $\phi_{2;V}^{\perp,{\rm I}}(x,\mu)$, $\phi_{2;V}^{\perp,{\rm II}}(x,\mu)$ and $\phi_{2;V}^{\perp,{\rm III}}(x,\mu)$ give broadly similar but not identical descriptions for the leading-twist transverse DA shapes for each meson. Specifically, $\phi_{2;\rho}^{\perp,{\rm I}}(x,\mu)$ and $\phi_{2;\rho}^{\perp,{\rm III}}(x,\mu)$ give similar DA shapes and are close to the BSWF~\cite{Serna:2022yfp} and DSE~\cite{Gao:2014bca} predictions. The main differences between them and $\phi_{2;\rho}^{\perp,{\rm II}}(x,\mu)$ lie in the central peak region. Similarly, $\phi_{2;K^\ast}^{\perp,{\rm I}}(x,\mu)$ and $\phi_{2;K^\ast}^{\perp,{\rm III}}(x,\mu)$ almost overlap and are very close to the QCD SR result in Ref.~\cite{Ball:2007zt}, while the $\phi_{2;K^\ast}^{\perp,{\rm II}}(x,\mu)$ shows a more pronounced degree of asymmetry. However, the curves for $\phi_{2;\phi}^{\perp,{\rm II}}(x,\mu)$ and $\phi_{2;\phi}^{\perp,{\rm III}}(x,\mu)$ are very close to each other. The above cases are different from our research results on vector meson leading-twist DAs $\phi_{2;V}^\parallel(x,\mu)$~\cite{Luo:2026dpg}, where the curves for $\phi_{2;V}^\parallel(x,\mu)$ given by these three model (mark with superscripts ``PLP'', ``TF'' and ``DSE'', respectively) are basically consistent with each other. In Ref.~\cite{Luo:2026dpg},
\begin{align}
&\phi_{2;\rho}^{\parallel;{\rm PLP}}(x = 0.5,\mu) =1.402 , \quad \phi_{2;\rho}^{\parallel;{\rm TF}}(x = 0.5,\mu) = 1.467, \nonumber\\
&\phi_{2;\rho}^{\parallel;{\rm DSE}}(x = 0.5,\mu) =1.423 , \quad \phi_{2;K^\ast}^{\parallel;{\rm PLP}}(x = 0.5,\mu) =1.434 , \nonumber\\
&\phi_{2;K^\ast}^{\parallel;{\rm TF}}(x = 0.5,\mu) =1.412 , \quad \phi_{2;K^\ast}^{\parallel;{\rm DSE}}(x = 0.5,\mu) =1.442 , \nonumber\\
&\phi_{2;\phi}^{\parallel;{\rm PLP}}(x = 0.5,\mu) =1.468 , \quad \phi_{2;\phi}^{\parallel;{\rm TF}}(x = 0.5,\mu) =1.466 , \nonumber\\
&\phi_{2;\phi}^{\parallel;{\rm DSE}}(x = 0.5,\mu) =1.469 .
\label{eq:Lphix05}
\end{align}
In this work,
\begin{align}
&\phi_{2;\rho}^{\bot;{\rm I}}(x = 0.5,\mu) =1.327 , \quad \phi_{2;\rho}^{\bot;{\rm II}}(x = 0.5,\mu) =1.445 , \nonumber\\
&\phi_{2;\rho}^{\bot;{\rm III}}(x = 0.5,\mu) =1.314 , \quad \phi_{2;K^\ast}^{\bot;{\rm I}}(x = 0.5,\mu) =1.372 , \nonumber\\
&\phi_{2;K^\ast}^{\bot;{\rm II}}(x = 0.5,\mu) =1.266, \quad \phi_{2;K^\ast}^{\bot;{\rm III}}(x = 0.5,\mu) = 1.370 , \nonumber\\
&\phi_{2;\phi}^{\bot;{\rm I}}(x = 0.5,\mu) =1.432 , \quad \phi_{2;\phi}^{\bot;{\rm II}}(x = 0.5,\mu) =1.304 , \nonumber\\
&\phi_{2;\phi}^{\bot;{\rm III}}(x = 0.5,\mu) =1.329 ,
\label{eq:Tphix05}
\end{align}
Comparing the above values in Eq.~\eqref{eq:Lphix05} and \eqref{eq:Tphix05}, it can also be observed that the deviation of the leading-twist transverse DAs of vector mesons $\rho$, $K^\ast$ and $\phi$ from the asymptotic form is more significant than the corresponding longitudinal DAs, which is consistent with the research results of LQCD in Ref.~\cite{Hua:2020gnw}.

\subsection{Dependence of the Behaviors of $\phi_{2;V}^{\perp}(x,\mu)$ on the $\xi$ Moments $\langle\xi^n\rangle_{2;V}^\perp$}

\begin{table*}
\renewcommand{\arraystretch}{1.2}
\caption{Fitting results for $\phi_{2;\rho}^{\bot;{\rm I}}(x,\mu)$, $\phi_{2;\rho}^{\bot;{\rm II}}(x,\mu)$ and $\phi_{2;\rho}^{\bot;{\rm III}}(x,\mu)$ at $\mu=2~\rm{GeV}$ obtained by fitting the first several non-zero $\xi$-moments listed in Table~\ref{table:xin1}.}
\begin{tabular}{lccccccccccccccccccccccccc}
\hline\hline
  Model  &&NS       &&3  &&4  &&5  &&6 &&7   \\[1pt]
\hline
$\phi_{2;\rho}^{\bot;\rm{I}}(x,\mu)$      &&$\alpha$    &&0.614   &&0.616    &&0.615 &&0.615 &&0.612    \\[1pt]
              &&$\chi^2_{\rm{min}}/n_d$      &&0.013/2      &&0.022/3   &&0.026/4  &&0.027/5  &&0.063/6  \\[1pt]
              &&$P_{\chi^2_{\rm{min}}}$      &&$99.33\%$  &&$99.91\%$   &&$99.99\%$  &&$99.99\%$ &&$99.99\%$     \\[1pt]
 \hline
$\phi_{2;\rho}^{\bot;\rm{II}}(x,\mu)$     &&$a_{2;\rho}^{\bot;2}$   &&0.109    &&0.108    &&0.105  &&0.103 &&0.098 \\[1pt]
               &&$a_{2;\rho}^{\bot;4}$          &&0.035      &&0.039         &&0.046   &&0.050   &&0.059     \\[1pt]
              &&$\chi^2_{\rm{min}}/n_d$      &&0.006/1      &&0.016/2        &&0.091/3   &&0.140/4  &&0.347/5        \\[1pt]
              &&$P_{\chi^2_{\rm{min}}}$      &&$93.94\%$    &&$99.20\%$      &&$99.29\%$  &&$99.76\%$  &&$99.67\%$   \\[1pt]
\hline
$\phi_{2;\rho}^{\bot;\rm{III}}(x,\mu)$     &&$\hat\alpha$   &&1.188    &&1.180    &&1.159  &&1.158 &&1.154\\[1pt]
               &&$\hat a_{2}$          &&0.032      &&0.029        &&0.021     &&0.021 &&0.021      \\[1pt]
              &&$\chi^2_{\rm{min}}/n_d$      &&0.001/1      &&0.001/2        &&0.025/3   &&0.035/4 &&0.123/5         \\[1pt]
              &&$P_{\chi^2_{\rm{min}}}$      &&$97.66\%$    &&$99.94\%$      &&$99.89\%$    &&$99.98\%$  &&$99.97\%$     \\[1pt]

\hline\hline
\end{tabular}
\label{xBta:1}
\end{table*}
\begin{table*}
\renewcommand{\arraystretch}{1.2}
\caption{Fitting results for $\phi_{2;K^\ast}^{\bot;{\rm I}}(x,\mu)$, $\phi_{2;K^\ast}^{\bot;{\rm II}}(x,\mu)$ and $\phi_{2;K^\ast}^{\bot;{\rm III}}(x,\mu)$ at $\mu=2~\rm{GeV}$ obtained by fitting the first several non-zero $\xi$-moments listed in Table~\ref{table:xin2}.}
\begin{tabular}{lccccccccccccccccccccccccc}
\hline\hline
  Model  &&NS       &&6  &&8  &&10   &&12 &&14 \\[1pt]
\hline
$\phi_{2;K^*}^{\bot;\rm{I}}(x,\mu)$      &&$\alpha$    &&0.765   &&0.771    &&0.772   &&0.773 &&0.772\\[1pt]
              &&$\beta$    &&0.646   &&0.652    &&0.654    &&0.657    &&0.658\\[1pt]
              &&$\chi^2_{\rm{min}}/n_d$      &&0.221/4      &&0.266/6   &&0.556/8   &&1.098/10  &&1.986/12  \\[1pt]
              &&$P_{\chi^2_{\rm{min}}}$      &&$99.43\%$  &&$99.96\%$   &&$99.98\%$  &&$99.97\%$  &&$99.94\%$     \\[1pt]
 \hline
$\phi_{2;K^*}^{\bot;\rm{II}}(x,\mu)$     &&$a_{2;K^*}^{\bot;1}$   &&-0.070    &&-0.073    &&-0.074  &&-0.074 &&-0.074\\[1pt]
               &&$a_{2;K^*}^{\bot;2}$          &&0.096      &&0.098         &&0.101    &&0.102   &&0.104         \\[1pt]
              &&$\chi^2_{\rm{min}}/n_d$      &&0.496/4      &&1.498/6        &&1.802/8   &&1.914/10  &&2.319/12        \\[1pt]
              &&$P_{\chi^2_{\rm{min}}}$      &&$97.39\%$    &&$95.96\%$      &&$98.65\%$   &&$99.70\%$ &&$99.87\%$     \\[1pt]
\hline
$\phi_{2;K^*}^{\bot;\rm{III}}(x,\mu)$     &&$\hat \alpha$   &&1.194    &&1.199    &&1.200  &&1.203 &&1.203\\[1pt]
               &&$\hat a_1$          &&-0.071      &&-0.072         &&-0.072     &&-0.071   &&-0.071     \\[1pt]
              &&$\chi^2_{\rm{min}}/n_d$      &&0.176/4      &&0.435/6        &&0.458/8   &&0.619/10   &&0.927/12       \\[1pt]
              &&$P_{\chi^2_{\rm{min}}}$      &&$99.63\%$    &&$99.85\%$      &&$99.99\%$  &&$99.99\%$  &&$99.99\%$     \\[1pt]

\hline\hline
\end{tabular}
\label{xBta:2}
\end{table*}
\begin{table*}
\renewcommand{\arraystretch}{1.2}
\caption{Fitting results for $\phi_{2;\phi}^{\bot;{\rm I}}(x,\mu)$, $\phi_{2;\phi}^{\bot;{\rm II}}(x,\mu)$ and $\phi_{2;\phi}^{\bot;{\rm III}}(x,\mu)$ at $\mu=2~\rm{GeV}$ obtained by fitting the first several non-zero $\xi$-moments listed in Table~\ref{table:xin1}.}
\begin{tabular}{lccccccccccccccccccccccccc}
\hline\hline
  Model  &&NS       &&3  &&4  &&5   &&6   &&7 \\[1pt]
\hline
$\phi_{2;\phi}^{\bot;\rm{I}}(x,\mu)$      &&$\alpha$    &&0.811   &&0.819    &&0.827 &&0.836 &&0.841 \\[1pt]
              &&$\chi^2_{\rm{min}}/n_d$      &&0.557/2      &&0.736/3   &&1.000/4   &&1.560/5 &&1.831/6 \\[1pt]
              &&$P_{\chi^2_{\rm{min}}}$      &&$75.70\%$  &&$86.48\%$   &&$90.98\%$   &&$90.60\%$   &&$93.45\%$    \\[1pt]
 \hline
$\phi_{2;\phi}^{\bot;\rm{II}}(x,\mu)$     &&$a_{2;\phi}^{\bot;2}$   &&0.067   &&0.066    &&0.065 &&0.066 &&0.066 \\[1pt]
               &&$a_{2;\phi}^{\bot;4}$          &&-0.020      &&-0.017         &&-0.015     &&-0.017   &&-0.017  \\[1pt]
              &&$\chi^2_{\rm{min}}/n_d$      &&0.084/1      &&0.096/2        &&0.100/3    &&0.113/4  &&0.114/5    \\[1pt]
              &&$P_{\chi^2_{\rm{min}}}$      &&$77.25\%$    &&$95.32\%$      &&$99.19\%$  &&$99.85\%$  &&$99.98\%$   \\[1pt]
\hline
$\phi_{2;\phi}^{\bot;\rm{III}}(x,\mu)$     &&$\hat\alpha$   &&1.705    &&1.662    &&1.646  &&1.661 &&1.647\\[1pt]
               &&$\hat a_2$          &&0.101      &&0.093         &&0.090    &&0.093 &&0.090      \\[1pt]
              &&$\chi^2_{\rm{min}}/n_d$      &&0.096/1      &&0.112/2        &&0.118/3   &&0.124/4  &&0.131/5      \\[1pt]
              &&$P_{\chi^2_{\rm{min}}}$      &&$75.69\%$    &&$94.55\%$      &&$98.96\%$ &&$99.81\%$    &&$99.96\%$    \\[1pt]

\hline\hline
\end{tabular}
\label{xBta:3}
\end{table*}
\begin{figure*}
    \begin{tabular}{cc}
        \includegraphics[width=0.3\textwidth]{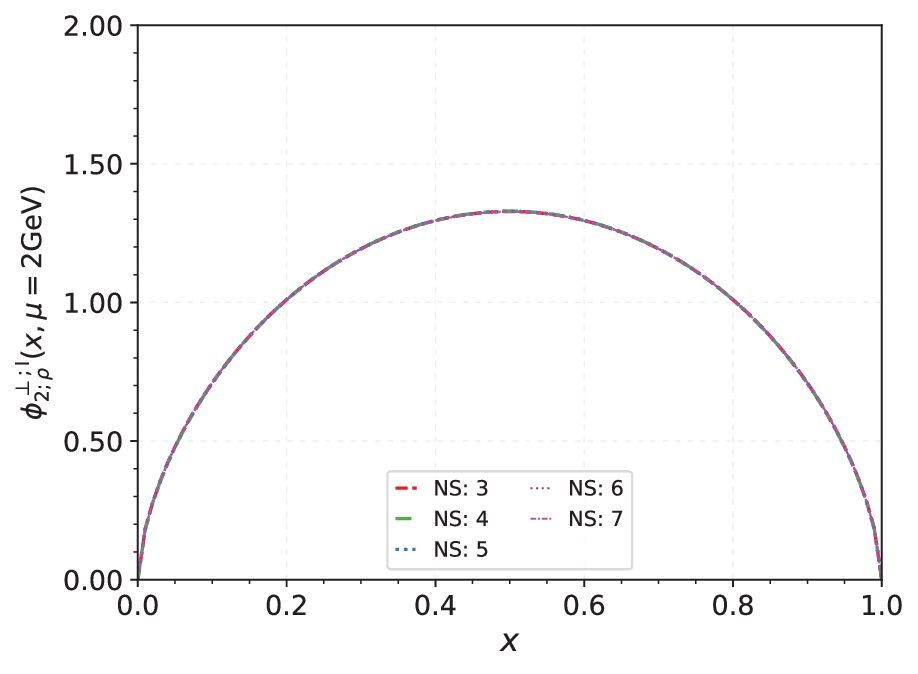} &
        \includegraphics[width=0.3\textwidth]{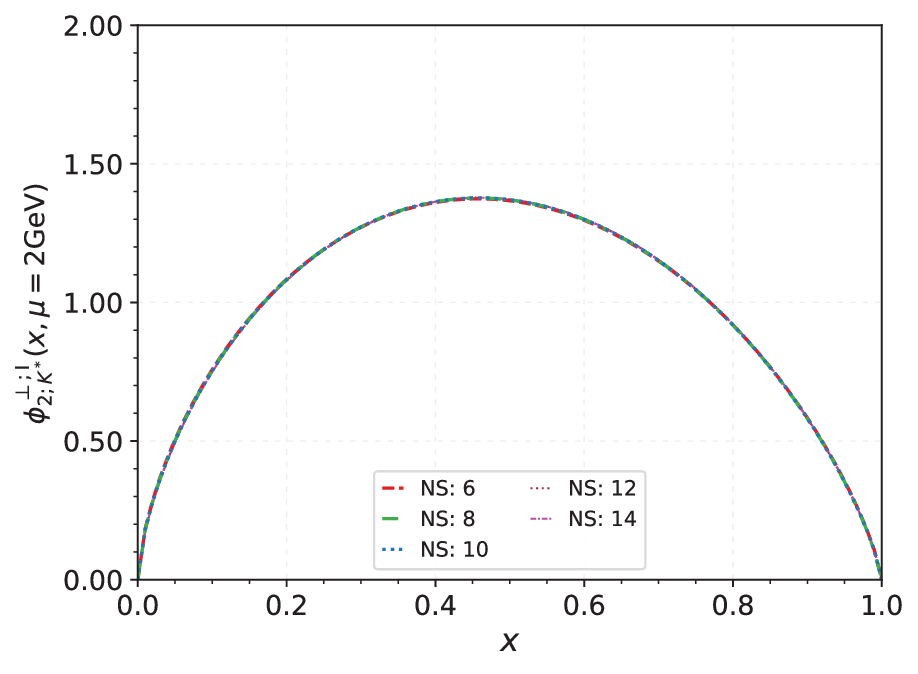}
        \includegraphics[width=0.3\textwidth]{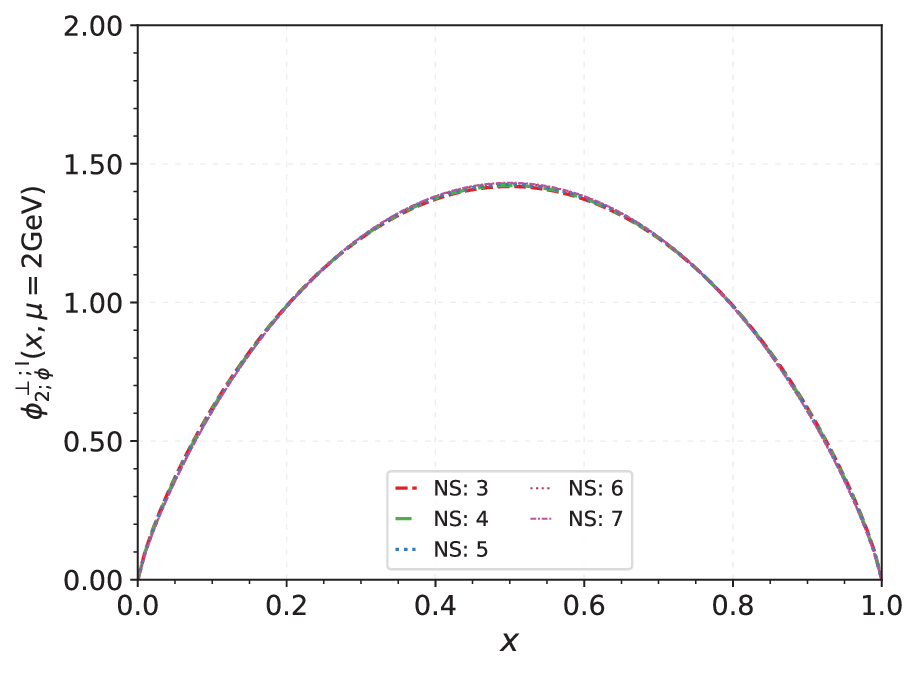}
        \\
       \includegraphics[width=0.3\textwidth]{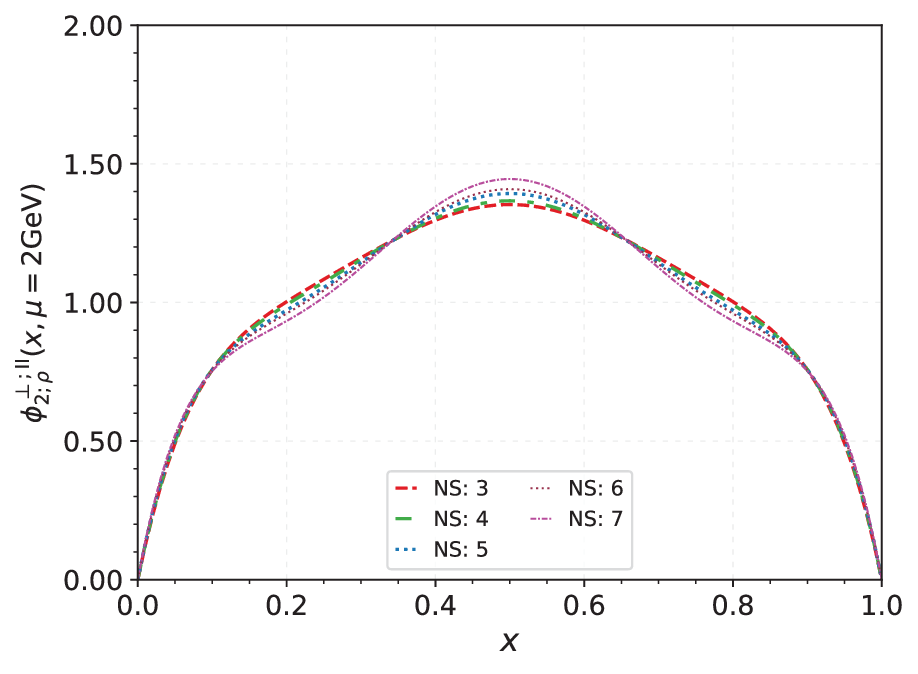}&
        \includegraphics[width=0.3\textwidth]{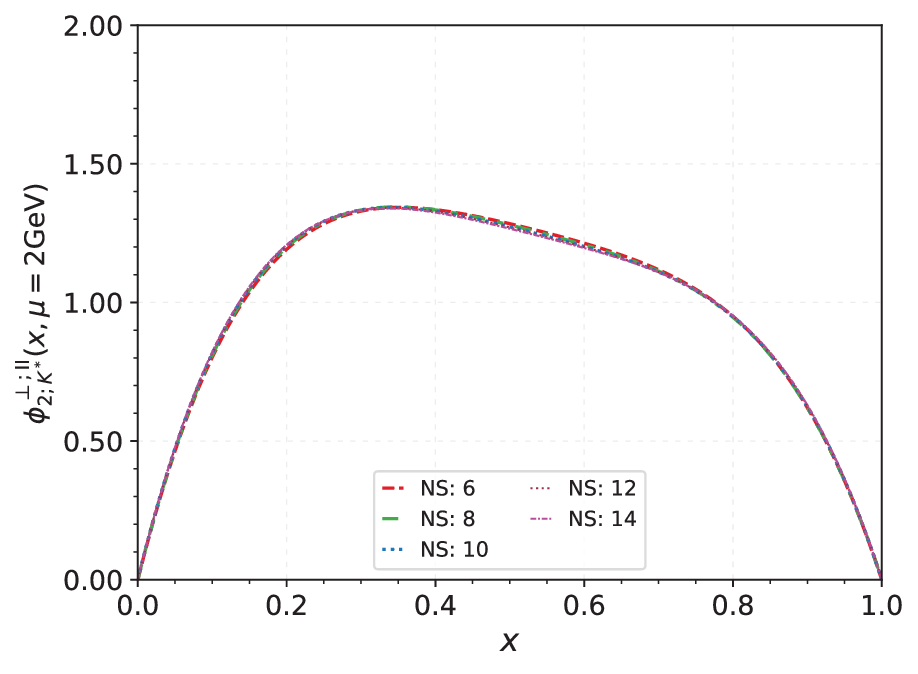}
        \includegraphics[width=0.3\textwidth]{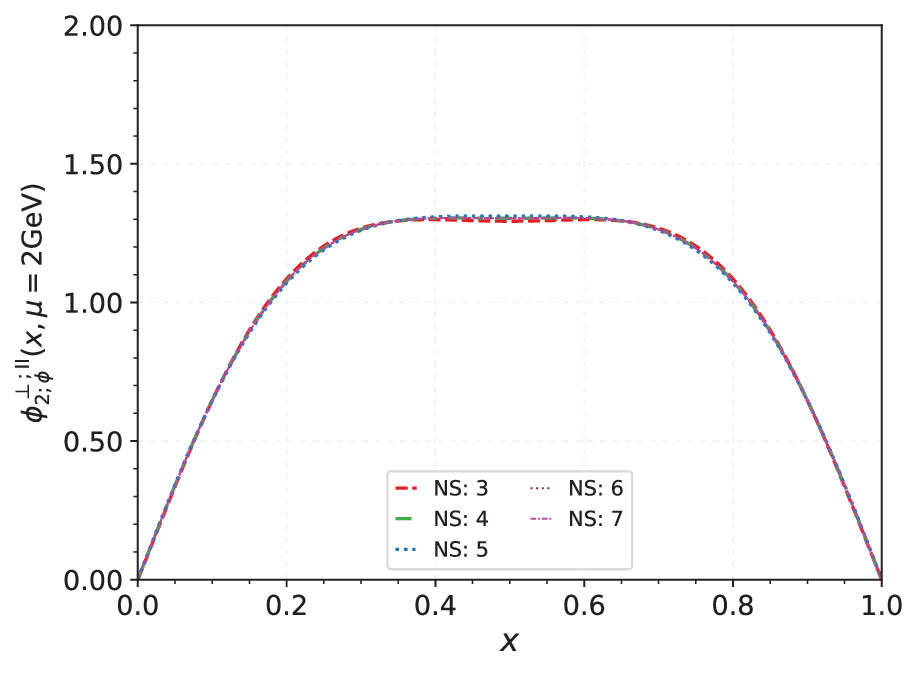}
        \\
         \includegraphics[width=0.3\textwidth]{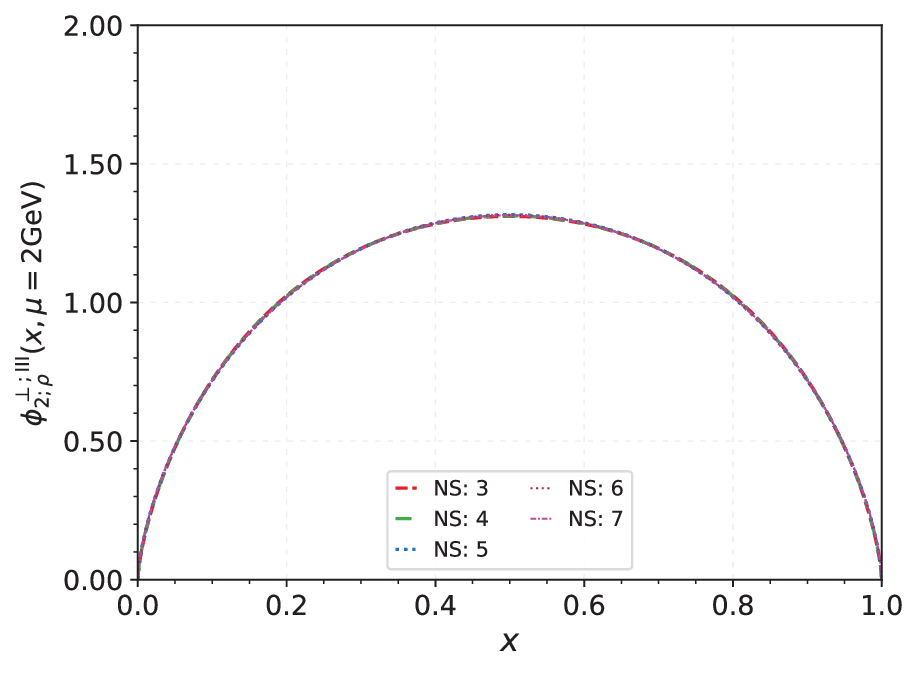}&
          \includegraphics[width=0.3\textwidth]{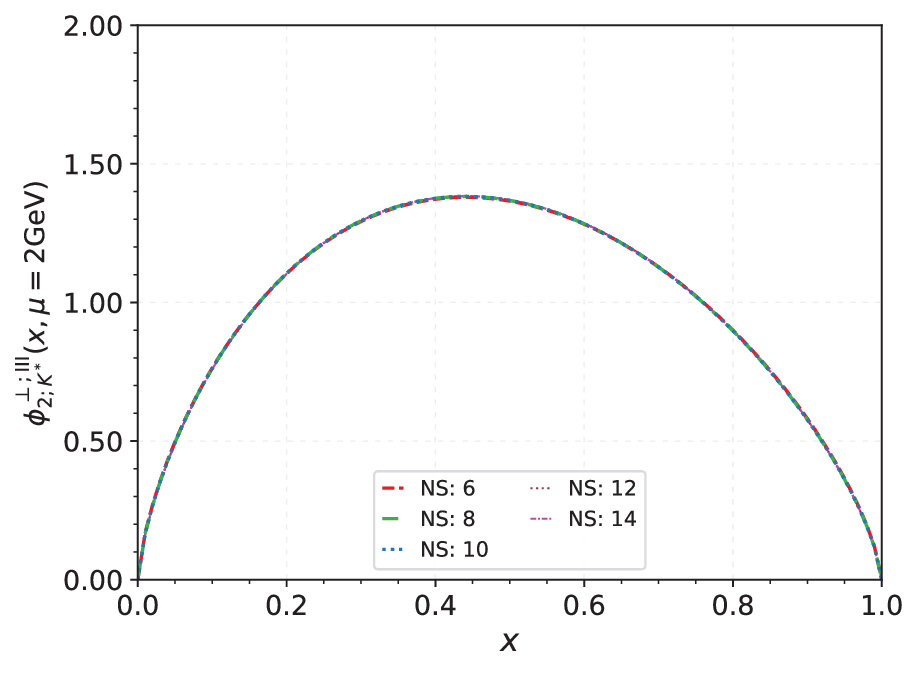}
        \includegraphics[width=0.3\textwidth]{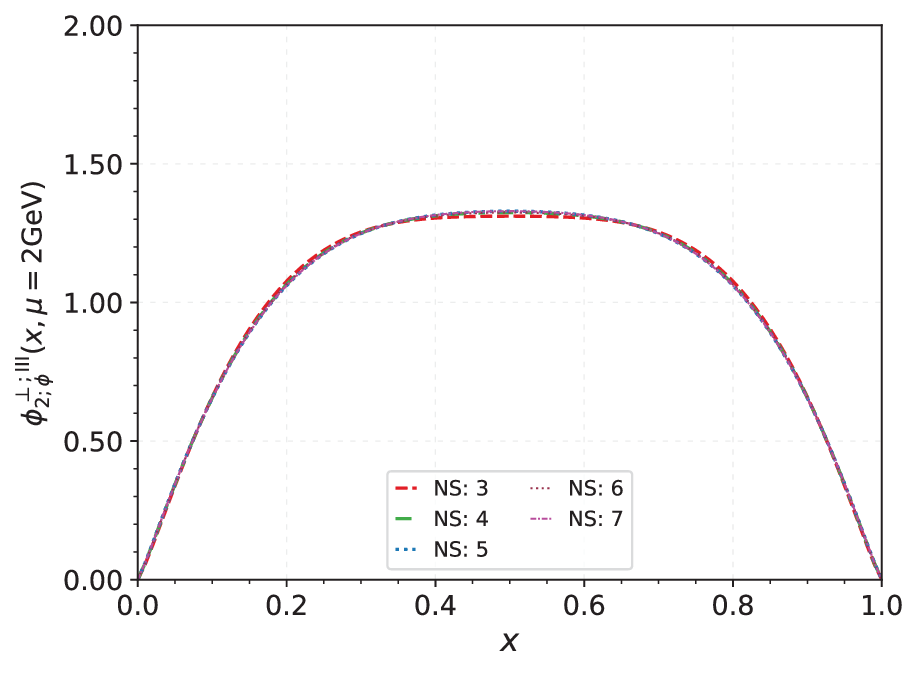}
    \end{tabular}
    \caption{Curves of $\phi_{2;\rho}^\bot$, $\phi_{2;K^\ast}^\bot$ and $\phi_{2;\phi}^\bot$ at $\mu=2~\rm{GeV}$ with different NS obtained by fitting with the models $\phi_{2;V}^{\perp;{\rm I}}$, $\phi_{2;V}^{\perp;{\rm II}}$, and $\phi_{2;V}^{\perp;{\rm III}}$.}
    \label{xBfg:1}
\end{figure*}

To examine the effects of higher-order $\xi$ moments on the DA behaviors, we divide the values of $\langle \xi^n \rangle_{2;\rho(\phi)}^{\perp}$ listed in Table~\ref{table:xin1} into the following fitting sample groups by progressively including higher-order $\xi$ moments,
\begin{align}
\rm{NS}:3, ~ &\big\{ \langle\xi^2\rangle_{2;\rho(\phi)}^\perp, ~\langle\xi^4\rangle_{2;\rho(\phi)}^\perp, ~\langle\xi^6\rangle_{2;\rho(\phi)}^\perp \big\}, \nonumber\\
\rm{NS}:4, ~ &\big\{ \langle\xi^2\rangle_{2;\rho(\phi)}^\perp, ~\langle\xi^4\rangle_{2;\rho(\phi)}^\perp, ~\langle\xi^6\rangle_{2;\rho(\phi)}^\perp, ~\langle\xi^8\rangle_{2;\rho(\phi)}^\perp \big\},\nonumber\\
\rm{NS}:5, ~ &\big\{ \langle\xi^2\rangle_{2;\rho(\phi)}^\perp, ~\langle\xi^4\rangle_{2;\rho(\phi)}^\perp, ~\langle\xi^6\rangle_{2;\rho(\phi)}^\perp, ~\langle\xi^8\rangle_{2;\rho(\phi)}^\perp, \nonumber\\
&\langle\xi^{10}\rangle_{2;\rho(\phi)}^\perp \big\},\nonumber\\
\rm{NS}:6, ~ &\big\{ \langle\xi^2\rangle_{2;\rho(\phi)}^\perp, ~\langle\xi^4\rangle_{2;\rho(\phi)}^\perp, ~\langle\xi^6\rangle_{2;\rho(\phi)}^\perp, ~\langle\xi^8\rangle_{2;\rho(\phi)}^\perp, \nonumber\\
&\langle\xi^{10}\rangle_{2;\rho(\phi)}^\perp,~\langle\xi^{12}\rangle_{2;\rho(\phi)}^\perp\big\},\nonumber\\
\rm{NS}:7, ~ &\big\{ \langle\xi^2\rangle_{2;\rho(\phi)}^\perp, ~\langle\xi^4\rangle_{2;\rho(\phi)}^\perp, ~\langle\xi^6\rangle_{2;\rho(\phi)}^\perp, ~\langle\xi^8\rangle_{2;\rho(\phi)}^\perp, \nonumber\\
&\langle\xi^{10}\rangle_{2;\rho(\phi)}^\perp, ~\langle\xi^{12}\rangle_{2;\rho(\phi)}^\perp,~\langle\xi^{14}\rangle_{2;\rho(\phi)}^\perp\big\},
\end{align}
where, NS denotes the number of fitting samples. Similarly, for the values of $\langle \xi^n \rangle_{2;K^\ast}^{\perp}$ listed in Table~\ref{table:xin2} we take,
\begin{align}
\rm{NS}:6, ~ &\big\{ \langle\xi^1\rangle_{2;K^\ast}^\perp, ~\langle\xi^2\rangle_{2;K^\ast}^\perp, ~\langle\xi^3\rangle_{2;K^\ast}^\perp, ~\langle\xi^4\rangle_{2;K^\ast}^\perp, \nonumber\\
&\langle\xi^5\rangle_{2;K^\ast}^\perp, ~\langle\xi^6\rangle_{2;K^\ast}^\perp \big\}, \nonumber\\
\rm{NS}:8, ~ &\big\{ \langle\xi^1\rangle_{2;K^\ast}^\perp, ~\langle\xi^2\rangle_{2;K^\ast}^\perp, ~\langle\xi^3\rangle_{2;K^\ast}^\perp, ~\langle\xi^4\rangle_{2;K^\ast}^\perp, \nonumber\\
&\langle\xi^5\rangle_{2;K^\ast}^\perp, ~\langle\xi^6\rangle_{2;K^\ast}^\perp, ~\langle\xi^7\rangle_{2;K^\ast}^\perp, ~\langle\xi^8\rangle_{2;K^\ast}^\perp \big\}\nonumber\\
\rm{NS}:10, ~ &\big\{ \langle\xi^1\rangle_{2;K^\ast}^\perp, ~\langle\xi^2\rangle_{2;K^\ast}^\perp, ~\langle\xi^3\rangle_{2;K^\ast}^\perp, ~\langle\xi^4\rangle_{2;K^\ast}^\perp, \nonumber\\
&\langle\xi^5\rangle_{2;K^\ast}^\perp, ~\langle\xi^6\rangle_{2;K^\ast}^\perp, ~\langle\xi^7\rangle_{2;K^\ast}^\perp, ~\langle\xi^8\rangle_{2;K^\ast}^\perp, \nonumber\\
&\langle\xi^9\rangle_{2;K^\ast}^\perp, ~\langle\xi^{10}\rangle_{2;K^\ast}^\perp \big\},\nonumber\\
\rm{NS}:12, ~ &\big\{ \langle\xi^1\rangle_{2;K^\ast}^\perp, ~\langle\xi^2\rangle_{2;K^\ast}^\perp, ~\langle\xi^3\rangle_{2;K^\ast}^\perp, ~\langle\xi^4\rangle_{2;K^\ast}^\perp, \nonumber\\
&\langle\xi^5\rangle_{2;K^\ast}^\perp, ~\langle\xi^6\rangle_{2;K^\ast}^\perp, ~\langle\xi^7\rangle_{2;K^\ast}^\perp, ~\langle\xi^8\rangle_{2;K^\ast}^\perp, \nonumber\\
&\langle\xi^9\rangle_{2;K^\ast}^\perp, ~\langle\xi^{10}\rangle_{2;K^\ast}^\perp, ~\langle\xi^{11}\rangle_{2;K^\ast}^\perp,~\langle\xi^{12}\rangle_{2;K^\ast}^\perp\big\},
\nonumber\\
\rm{NS}:14, ~ &\big\{ \langle\xi^1\rangle_{2;K^\ast}^\perp, ~\langle\xi^2\rangle_{2;K^\ast}^\perp, ~\langle\xi^3\rangle_{2;K^\ast}^\perp, ~\langle\xi^4\rangle_{2;K^\ast}^\perp, \nonumber\\
&\langle\xi^5\rangle_{2;K^\ast}^\perp, ~\langle\xi^6\rangle_{2;K^\ast}^\perp, ~\langle\xi^7\rangle_{2;K^\ast}^\perp, ~\langle\xi^8\rangle_{2;K^\ast}^\perp, \nonumber\\
&\langle\xi^9\rangle_{2;K^\ast}^\perp, ~\langle\xi^{10}\rangle_{2;K^\ast}^\perp, ~\langle\xi^{11}\rangle_{2;K^\ast}^\perp,~\langle\xi^{12}\rangle_{2;K^\ast}^\perp,\nonumber\\
~&\langle\xi^{13}\rangle_{2;K^\ast}^\perp,~\langle\xi^{14}\rangle_{2;K^\ast}^\perp\big\}.
\end{align}
The fitting results for models $\phi_{2;V}^{\perp;{\rm I}}$, $\phi_{2;V}^{\perp;{\rm II}}$, and $\phi_{2;V}^{\perp;{\rm III}}$ at $\mu = 2~\rm GeV$ are listed in Tables~\ref{xBta:1}, \ref{xBta:2} and \ref{xBta:3}, respectively. From these results, one can find that
 \begin{itemize}
\item The goodness of fit for the models $\phi_{2;\rho}^{\perp;{\rm I}}$, $\phi_{2;\rho}^{\perp;{\rm II}}$ and $\phi_{2;\rho}^{\perp;{\rm III}}$ remain above $90\%$ with different NS. As the NS increases, the parameter of model $\phi_{2;\rho}^{\perp;{\rm I}}$ show only small changes, while the fitting parameters of $\phi_{2;\rho}^{\perp;{\rm II}}$ and $\phi_{2;\rho}^{\perp;{\rm III}}$ exhibit relatively more visible changes.
\item The goodness of fit for the models $\phi_{2;K^\ast}^{\perp;{\rm I}}$, $\phi_{2;K^\ast}^{\perp;{\rm II}}$ and $\phi_{2;K^\ast}^{\perp;{\rm III}}$ remain above $95\%$ for different NS. They all reach above $99\%$ at larger NS. Meanwhile, the optimal fitting parameters of each model show only small changes as NS increases.
\item The goodness of fit for the models $\phi_{2;\phi}^{\perp;{\rm I}}$, $\phi_{2;\phi}^{\perp;{\rm II}}$ and $\phi_{2;\phi}^{\perp;{\rm III}}$ increase slightly more significantly with the increase of NS compared to $\rho$ and $K^\ast$ meson. However, the obtained model parameters still change slightly.
\end{itemize}
The DA curves corresponding to the fitting parameters exhibited in Tables~\ref{xBta:1}, \ref{xBta:2} and \ref{xBta:3} are shown in Fig.~\ref{xBfg:1}. One can find that, except for flight differences in $\phi_{2;\rho}^{\perp;{\rm II}}$, all DA curves with the same model almost completely overlap with different NS.

To sum up, within the models and the range of $\xi$ moments considered in this work, the low-order $\xi$ moments appear to be sufficient to constrain the main shape features of the DAs. However, the calculation of higher-order $\xi$ moments is still necessary. They provide additional nonperturbative constraints and allow us to examine the stability of the DA behavior obtained and the internal consistency among the calculated $\xi$ moments of different orders.

\subsection{$D\to K^\ast\ell\nu_{\ell}$ semileptonic decay}
As an application of the leading-twist transverse DA of the $K^\ast$ meson obtained in this work, we study the semileptonic decay $D\to K^\ast\ell\nu_{\ell}~(\ell = e, \mu)$ within the light-cone QCD sum rules (LCSRs). We refer to the LCSR calculation for the $B\to K^\ast$ transition form factors (TFFs) in Ref.~\cite{Cheng:2017bzz} obtained based on the conventional current correlator. Only appropriate substitutions are needed throughout the entire calculation process and results to obtain the $D\to K^\ast$ TFFs. Specifically, we start from a correlation function containing the $c\to s$ weak current and the $D$-meson interpolating current. In addition, the isolated $B$-meson pole in the hadronic representation is replaced as the $D$-meson pole (synchronous replacement of continuum spectral density and threshold), while the $b$ quark propagator in OPE is replaced as the $c$ quark propagator. Finally, one can extract the LCSRs for the $D\to K^\ast$ TFFs as follows,
\begin{widetext}
\begin{align}
A_1^{D\to K^*}(q^2)=&\frac{m_{K^*}m_c}{f_Dm_D^2(m_D+m_{K^*})}\int_0^1du\,e^{(m_D^2-\sigma(u))/M^2}
\Bigg\{\frac{m_{K^*}f_{K^*}^{\perp}\kappa(u)}{2u^2m_{K^*}^2}\Theta\big(\chi(u,s_0)\big)\phi_{2;K^*}^{\perp}(u)+
\frac{m_{K^*}f_{K^*}^{\perp}}{2u}\Theta\big(\chi(u,s_0)\big)
\nonumber\\
&\times\psi_{3;K^*}^{\parallel}(u)+\frac{m_cf_{K^*}^{\parallel}}{u}\Theta\big(\chi(u,s_0)\big)\phi_{3;K^*}^{\perp}(u)
-m_{K^*}f_{K^*}^{\perp}\Bigg[\frac{m_c^2\kappa(u)}{8u^4M^4}\widetilde{\widetilde{\Theta}}\big(\chi(u,s_0)\big)
+\frac{\kappa(u)-2m_c^2}{8u^3M^2}\widetilde{\Theta}\big(\chi(u,s_0)\big)
\nonumber\\
&
-\frac{1}{8u^2}\Theta\big(\chi(u,s_0)\big)\Bigg]\phi_{4;K^*}^{\perp}(u)-\frac{m_cm_{K^*}^2f_{K^*}^{\parallel}}{u^2M^2}
\widetilde{\Theta}\big(\chi(u,s_0)\big)\int_0^u dt\int_0^t dr\,\Big[\psi_{4;K^*}^{\parallel}(r)+\phi_{2;K^*}^{\parallel}(r)-2\phi_{3;K^*}^{\perp}(r)\Big]
\nonumber\\
&-m_{K^*}f_{K^*}^{\perp}
\Bigg[\frac{\kappa(u)}{u^3M^2}\widetilde{\Theta}\big(\chi(u,s_0)\big)-\frac{1}{u^2}\Theta\big(\chi(u,s_0)\big)\Bigg]
\int_0^u dt\int_0^t dr\,\Big[\phi_{3;K^*}^{\parallel}(r)-\frac12\phi_{2;K^*}^{\perp}(r)
-\frac12\psi_{4;K^*}^{\perp}(r)\Big]
\nonumber\\
&-m_{K^*}f_{K^*}^{\perp}\Bigg[\frac{2m_c^2}{2u^2M^2}\widetilde{\Theta}\big(\chi(u,s_0)\big)
+\frac{1}{2u}\Theta\big(\chi(u,s_0)\big)\Bigg]\int_0^u dt\,\Big[\psi_{4;K^*}^{\perp}(t)-\phi_{2;K^*}^{\perp}(t)
\Big]\Bigg\}
\nonumber\\
&+\frac{m_cm_{K^*}^2}{12f_Dm_D^2(m_D+m_{K^*})}\int_0^1dv\int_0^1du\int_0^1d\mathcal D\,
e^{(m_D^2-\sigma(u))/M^2}\frac{\widetilde{\Theta}\big(\chi(u,s_0)\big)}{u^2M^2}
\Bigg\{f_{K^*}^{\perp}\Bigg[\widetilde{\Psi}_{4;K^*}^{\perp}(\underline{\alpha})
\nonumber\\
&
-12\Big(\Psi_{4;K^*}^{\perp}(\underline{\alpha})-2v\Psi_{4;K^*}^{\perp}(\underline{\alpha})+
2\Phi_{4;K^*}^{\perp(1)}(\underline{\alpha})-2\Phi_{4;K^*}^{\perp(2)}(\underline{\alpha})+4v\Phi_{4;K^*}^{\perp(2)}(\underline{\alpha})
\Big)\Bigg]\Big(m_D^2-m_{K^*}^2+2um_{K^*}^2\Big)
\nonumber\\
&+2m_cm_{K^*}f_{K^*}^{\parallel}\Big[\widetilde{\Phi}_{3;K^*}^{\parallel}(\underline{\alpha})
+12\Phi_{3;K^*}^{\parallel}(\underline{\alpha})\Big]\Bigg\},
\label{eq:A1_expanded}
\end{align}
\begin{align}
A_2^{D\to K^*}(q^2)=&\frac{m_{K^*}m_c(m_D+m_{K^*})}{2f_Dm_D^2}\int_0^1du\,e^{(m_D^2-\sigma(u))/M^2}
\Bigg\{\frac{m_{K^*}f_{K^*}^{\perp}}{um_{K^*}^2}\Theta\big(\chi(u,s_0)\big)\phi_{2;K^*}^{\perp}(u)
-\frac{m_cf_{K^*}^{\perp}}{uM^2}\widetilde{\Theta}\big(\chi(u,s_0)\big)
\nonumber\\
&
\times\psi_{3;K^*}^{\parallel}(u)-\frac{m_{K^*}f_{K^*}^{\perp}}{4}\Bigg[\frac{m_c^2}{u^3M^4}
\widetilde{\widetilde{\Theta}}\big(\chi(u,s_0)\big)+\frac{1}{u^2M^2}\widetilde{\Theta}\big(\chi(u,s_0)\big)
\Bigg]\phi_{4;K^*}^{\perp}(u)+\frac{2m_cf_{K^*}^{\parallel}}{u^2M^2}\widetilde{\Theta}\big(\chi(u,s_0)\big)
\nonumber\\
&
\times\int_0^u dt\,\Big[\phi_{2;K^*}^{\parallel}(t)-\phi_{3;K^*}^{\perp}(t)\Big]-
\frac{m_{K^*}^2m_c^3f_{K^*}^{\parallel}}{2u^4M^6}\widetilde{\widetilde{\widetilde{\Theta}}}
\big(\chi(u,s_0)\big)\int_0^u dt\,\phi_{4;K^*}^{\parallel}(t)+\frac{2m_cm_{K^*}^2f_{K^*}^{\parallel}}{u^2M^4}
\nonumber\\
&
\times\widetilde{\widetilde{\Theta}}\big(\chi(u,s_0)\big)\int_0^u dt\int_0^t dr\,
\Big[\psi_{4;K^*}^{\parallel}(r)+\phi_{2;K^*}^{\parallel}(r)-2\phi_{3;K^*}^{\perp}(r)\Big]
+2m_{K^*}f_{K^*}^{\perp}\Bigg[\frac{\kappa(u)-2m_c^2}{u^3M^4}
\nonumber\\
&
\times\widetilde{\widetilde{\Theta}}\big(\chi(u,s_0)\big)-\frac{1}{u^2M^2}\widetilde{\Theta}\big(\chi(u,s_0)\big)
\Bigg]\int_0^u dt\int_0^t dr\,\Big[\phi_{3;K^*}^{\parallel}(r)-\frac12\phi_{2;K^*}^{\perp}(r)
-\frac12\psi_{4;K^*}^{\perp}(r)\Big]
\nonumber\\
&
-\frac{m_{K^*}f_{K^*}^{\perp}}{uM^2}\widetilde{\Theta}\big(\chi(u,s_0)\big)\int_0^u dt\,\Big[\psi_{4;K^*}^{\perp}(t)-\phi_{2;K^*}^{\perp}(t)\Big]\Bigg\}+\frac{m_cm_{K^*}^2f_{K^*}^{\perp}(m_D+m_{K^*})}
{12f_Dm_D^2}\int_0^1dv\int_0^1du
\nonumber\\
&
\times\int_0^1d\mathcal D\,e^{(m_D^2-\sigma(u))/M^2}\frac{\widetilde{\Theta}\big(\chi(u,s_0)\big)}{u^2M^2}
\times\Bigg[\widetilde{\Psi}_{4;K^*}^{\perp}(\underline{\alpha})+12\Big(2v\Psi_{4;K^*}^{\perp}(\underline{\alpha})
-\Psi_{4;K^*}^{\perp}(\underline{\alpha})
\nonumber\\
&+(4v-2)\Phi_{4;K^*}^{\perp(1)}(\underline{\alpha})+2\Phi_{4;K^*}^{\perp(2)}(\underline{\alpha})
\Big)\Bigg],
\label{eq:A2_expanded}
\end{align}

\begin{align}
V^{D\to K^*}(q^2)=&\frac{m_c(m_D+m_{K^*})}{2f_Dm_D^2}\int_0^1du\,e^{(m_D^2-\sigma(u))/M^2}
\Bigg\{f_{K^*}^{\perp}\Theta\big(\chi(u,s_0)\big)\phi_{2;K^*}^{\perp}(u)+\frac{m_{K^*}m_cf_{K^*}^{\parallel}}{2u^2M^2}
\widetilde{\Theta}\big(\chi(u,s_0)\big)
\nonumber\\
&\times\psi_{3;K^*}^{\perp}(u)-\Bigg[\frac{m_c^2}{u^2M^4}\widetilde{\widetilde{\Theta}}\big(\chi(u,s_0)\big)
+\frac{1}{uM^2}\widetilde{\Theta}\big(\chi(u,s_0)\big)\Bigg]\frac{m_{K^*}^2f_{K^*}^{\perp}}{4}\phi_{4;K^*}^{\perp}(u)
\Bigg\}+\frac{m_{K^*}^2f_{K^*}^{\perp}}{6}
\nonumber\\
&\times\int_0^1dv\int_0^1du\int_0^1d\mathcal D\,e^{(m_D^2-\sigma(u))/M^2}
\frac{\widetilde{\Theta}\big(\chi(u,s_0)\big)}{u^2M^2}\Bigg[(2v-1)\widetilde{\Psi}_{4;K^*}^{\perp}(\underline
{\alpha})+12\Big(\Psi_{4;K^*}^{\perp}(\underline{\alpha})
\nonumber\\
&-2(v-1)\big[\Phi_{4;K^*}^{\perp(1)}(\underline{\alpha})
-\Phi_{4;K^*}^{\perp(2)}(\underline{\alpha})\big]\Big)\Bigg].
\label{eq:V_expanded}
\end{align}
\end{widetext}
where $m_{K^*}$ and $m_D$ are the masses of the $K^*$ and $D$ mesons, respectively, and $m_c$ is the charm quark mass. $f_D$ is decay constant of $D$ meson, $f_{K^*}^{\parallel}$ and $f_{K^*}^{\perp}$ are the longitudinal and transverse decay constants of the $K^*$ meson, respectively. The $\phi_{3;K^*}^{\|}$, $\phi_{3;K^*}^{\perp}$, $\psi_{3;K^*}^{\perp}$, and $\psi_{3;K^*}^{\parallel}$ are two-particle twist-3 DAs, $\phi_{4;K^*}^{\perp}$, $\phi_{4;K^*}^{\|}$ are a two-particle twist-4 DA. The $\Phi_{3;K^*}^{\parallel}$ and $\widetilde{\Phi}_{3;K^*}^{\parallel}$ are three-particle twist-3 DAs, $\Psi_{4;K^*}^{\perp}$, $\widetilde{\Psi}_{4;K^*}^{\perp}$, and $\Phi_{4;K^*}^{\perp(1,2)}$ are three-particle twist-4 DAs. $\int d\mathcal D= \int d\alpha_1 d\alpha_2 d\alpha_3\, \delta\big(1-\sum_{i=1}^{3}\alpha_i\big)$ with $\underline{\alpha}=\big\{\alpha_1,\alpha_2,\alpha_3\big\}$ corresponds to the momentum fractions carried by the quark, antiquark and gluon, respectively. $\kappa(u)=m_c^2+u^2m_{K^*}^2-q^2$, $\chi(u,s_0)=us_0-m_c^2+\bar u q^2-u\bar u m_{K^*}^2,$ $\sigma(u)=[m_c^2-\bar u(q^2-um_{K^*}^2)]/u$, $\qquad \bar u=1-u.$ $\Theta(\chi(u,s_0))$ is the usual step function. The definitions of $\widetilde{\Theta}(\chi(u,s_0))$ and $\widetilde{\widetilde{\Theta}}(\chi(u,s_0))$ include the corresponding surface terms $\delta(\chi(u_0,s_0))$ and $\Delta(\chi(u_0,s_0))$. The explicit definitions of these surface terms can be found in Ref.~\cite{Fu:2014uea}.

In order to perform numerical analysis, we take $\bar m_c(\bar m_c) = 1.2729\pm0.0045~{\rm GeV}$, $m_D = 1.869\pm0.001~{\rm GeV}$~\cite{ParticleDataGroup:2026mpi}, $f_{K^\ast}^{\parallel} = 217\pm5~\rm{MeV}$~\cite{Ball:2004rg}, $f^{\bot}_{K^\ast}(1~\rm{Gev}) = 170\pm10~\rm{MeV}$~\cite{Ball:2004rg}, and $f_D = 212 \pm 6 \rm~MeV$~ \cite{Bazavov:2017lyh}. The corresponding continuum thresholds and Borel parameters are taken as $s_{D}=6.5\pm0.5~{\rm {GeV}}^2$, $M_{A_1}^2=13.0\pm0.5~{\rm {GeV}}^2$, $M_{A_2}^2=19.0\pm0.5~{\rm {GeV}}^2$, and $M_V^2=22.0\pm0.5~{\rm {GeV}}^2$. The transverse DA $\phi_{2;K^\ast}^{\perp}$ obtained in this work and the longitudinal DA $\phi_{2;K^\ast}^{\parallel}$ obtained in our previous work are used together as the $K^\ast$ leading-twist nonperturbative inputs~\cite{Luo:2026dpg}. The remaining higher-twist DAs are adopted from Ref.~\cite{Cheng:2017bzz}.
\begin{figure}[t]
\centering
\begin{tabular}{lll}
        \includegraphics[width=0.45\textwidth]{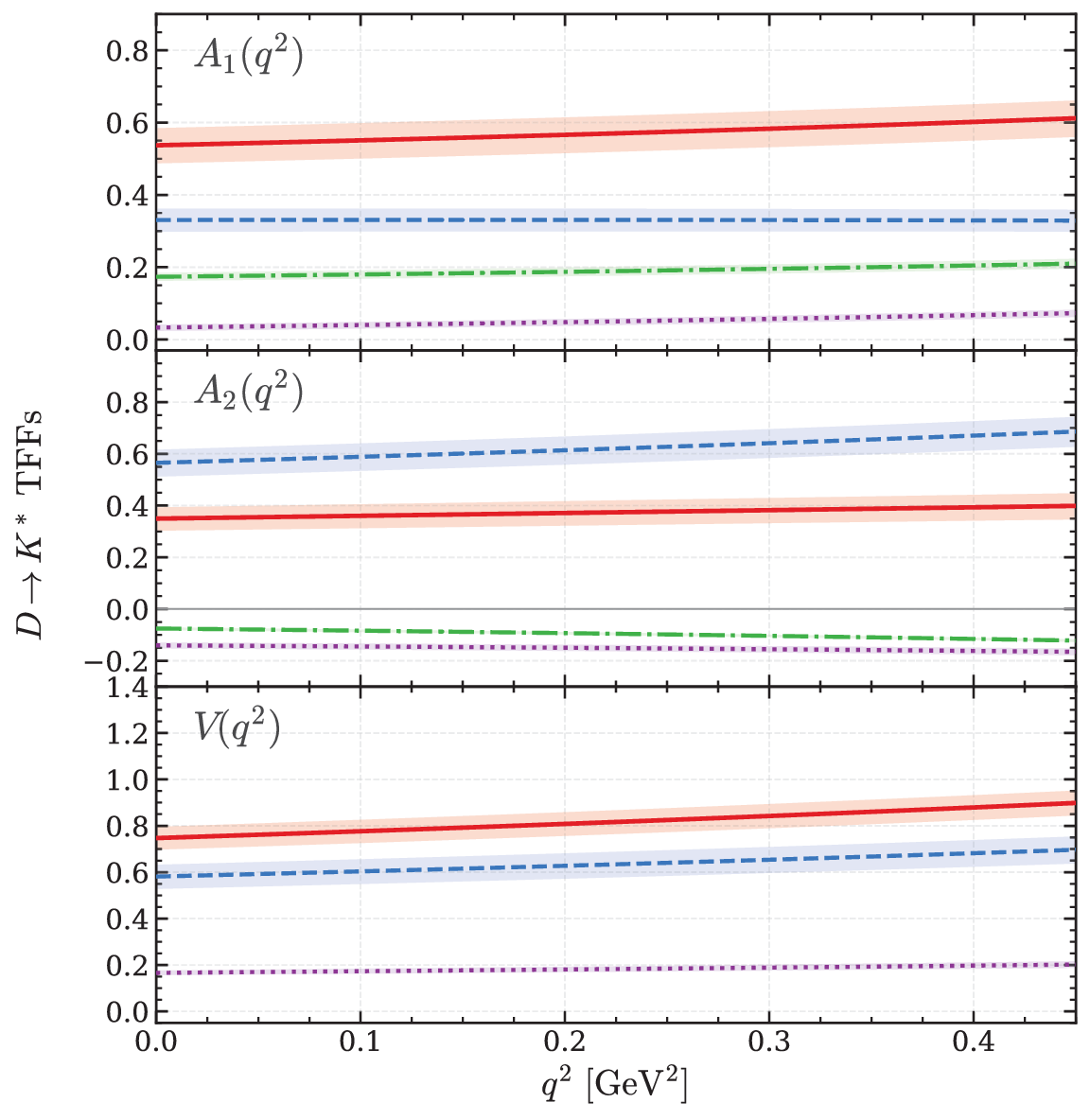}
\end{tabular}
\caption{$D\to K^\ast$ TFFs with the model $\phi_{2;K^\ast}^{\perp;{\rm I}}(x,\mu)$. The red solid lines show the total TFFs, while the blue dashed, green dash-dotted, and purple dotted lines represent the contributions proportional to $\phi_{2;V}^\perp(x,\mu)$, $\phi_{2;V}^\parallel(x,\mu)$, and the higher-twist DAs, respectively. In addition, the shaded bands indicate the theoretical uncertainties.}
\label{fig:TFFs}
\end{figure}
For the transverse DA $\phi_{2;K^*}^{\perp}$, we determine the parameters of models $\phi_{2;K^*}^{\perp;\mathrm{I}}(x,\mu)$, $\phi_{2;K^*}^{\perp;\mathrm{II}}(x,\mu)$, and $\phi_{2;K^*}^{\perp;\mathrm{III}}(x,\mu)$, by least-squares fits to all the $\xi$-moments at $\mu=1.4~\mathrm{GeV}$ listed in Table~\ref{table:xin2} (the fitted parameters are $\alpha=0.753$, $\beta=0.633$, $a_{2;K^*}^{\bot;1}=-0.077$, $a_{2;K^*}^{\bot;2}=0.114$, $\hat\alpha=1.179$, and $\hat a_1=-0.075$ respectively). We use the resulting three models, $\phi_{2;K^*}^{\perp;\mathrm{I}}(x,\mu)$, $\phi_{2;K^*}^{\perp;\mathrm{II}}(x,\mu)$, and $\phi_{2;K^*}^{\perp;\mathrm{III}}(x,\mu)$, to calculate the $D\to K^*$ TFFs. The results at the large recoil point $q^2=0$ are presented in Table~\ref{tab:TFFs_q2zero}. One can find that these three models bring about $0.14\%$ uncertainty for $A_1^{D\to K^\ast}(0)$, $0.20\%$ uncertainty for $A_2^{D\to K^\ast}(0)$, and $0.10\%$ uncertainty for $V^{D\to K^\ast}(0)$, respectively. Furthermore, our results for $A_1^{D\to K^\ast}(0)$ are in excellent agreement with the LQCD predictions of $0.53\pm0.03$~\cite{Simone:1995sm} and $0.52\pm0.07$~\cite{Lubicz:1990pi}. Our values for $A_2^{D\to K^\ast}(0)$ agree well with the LCSR result of $0.345^{+0.034}_{-0.037}$~\cite{Wu:2006rd}. Within uncertainties, our predictions for $V^{D\to K^\ast}(0)$ are consistent with the LFQM result of $0.777$~\cite{Demchuk:1997uz} and the LCSR result of $0.791^{+0.024}_{-0.026}$~\cite{Wu:2006rd}.
\begin{table}[t]
\centering
\caption{Predictions for the $D\to K^*$ TFFs $V^{D\to K^*}(0)$, $A^{D\to K^*}_{1,2}(0)$, at the large recoil point $q^2=0$ using the three leading-twist transverse DA models.}
\label{tab:TFFs_q2zero}
\renewcommand{\arraystretch}{1.4}
\begin{tabular}{cccc}
\hline\hline
Model & $A_1^{D\to K^\ast}(0)$ & $A_2^{D\to K^\ast}(0)$ & $V^{D\to K^\ast}(0)$ \\
\hline
$\phi_{2;K^*}^{\perp;\mathrm{I}}(x,\mu)$
& $0.537^{+0.047}_{-0.049}$
& $0.350^{+0.043}_{-0.047}$
& $0.747^{+0.048}_{-0.050}$ \\
$\phi_{2;K^*}^{\perp;\mathrm{II}}(x,\mu)$
& $0.534^{+0.049}_{-0.051}$
& $0.337^{+0.045}_{-0.048}$
& $0.735^{+0.049}_{-0.051}$ \\
$\phi_{2;K^*}^{\perp;\mathrm{III}}(x,\mu)$
& $0.538^{+0.049}_{-0.050}$
& $0.349^{+0.044}_{-0.047}$
& $0.747^{+0.049}_{-0.050}$\\
\hline\hline
\end{tabular}
\end{table}

Using the model $\phi_{2;K^\ast}^{\perp;{\rm I}}(x,\mu)$, we further present the $q^2$ dependence of $A_1^{D\to K^\ast}(q^2)$, $A_2^{D\to K^\ast}(q^2)$, and $V^{D\to K^\ast}(q^2)$ in the low and intermediate $q^2$ region ($q^2\in [0, (m_{D} - m_V)^2\times45\%]$) accessible to LCSRs in Fig.~\ref{fig:TFFs}. The contributions proportional to $\phi_{2;V}^\perp(x,\mu)$, $\phi_{2;V}^\parallel(x,\mu)$, and the higher-twist DAs are also shown in Fig.~\ref{fig:TFFs}. One can find that, the contributions from the vector meson leading-twist transverse DA $\phi_{2;K^\ast}^{\perp}(x,\mu)$ are absolutely dominant for the $D\to K^\ast$ TFFs.

\begin{table*}
\footnotesize
\renewcommand{\arraystretch}{1.3}
\caption{Branching fractions of $D\to {K}^\ast\ell\nu_{\ell}$ (in units $10^{-2}$) with $\ell=(e,\mu)$, together with available experimental data and other theoretical predictions.} \label{tab:br}
\begin{tabular}{lllll}
\hline
Method~~~~~~~~~ &$D^0\to K^{*-} e^+\nu_{e}$~~~~~~ &$D^0\to K^{*-} \mu^+\nu_{\mu}$~~~~~~~~~~ & $D^+\to \bar{K}^{*0} e^+\nu_{e}$~~~~~~~~ & $D^+\to \bar{K}^{*0} \mu^+\nu_{\mu}$ \\
\hline
This work I &$2.02^{-0.31}_{+0.30}$& $2.01^{-0.31}_{+0.30}$ & $5.10_{-0.79}^{+0.76}$ & $5.05_{-0.78}^{+0.76}$ \\
This work II &$2.07^{-0.33}_{+0.32}$& $2.05^{-0.33}_{+0.31}$ & $5.21_{-0.83}^{+0.80}$ & $5.16_{-0.82}^{+0.79}$ \\
This work III &$2.04^{-0.32}_{+0.31}$& $2.02^{-0.31}_{+0.30}$ & $5.13_{-0.80}^{+0.77}$ & $5.10_{-0.79}^{+0.76}$ \\
PDG~\cite{ParticleDataGroup:2026mpi} &$2.16\pm0.16$&$2.01\pm0.06$ &$5.40\pm0.10$ & $5.26\pm0.15$ \\
BESIII'19~\cite{BESIII:2018jjm} &$2.033(46)(47)$ & $\cdots$ & $\cdots$ & $\cdots$ \\
BESIII'24~\cite{BESIII:2024qnx}  &$\cdots$ & $2.073(39)(32)$ & $\cdots$& $\cdots$ \\
BESIII(I)'25~\cite{BESIII:2025wex}  &$\cdots$ & $1.948(33)(36)$ & $\cdots$& $\cdots$ \\
BESIII(II)'25~\cite{BESIII:2025fso}  &$\cdots$ & $\cdots$ & $5.29(7)(6)$& $4.99(10)(5)$ \\
CLEO(I)'05~\cite{CLEO:2005cuk} &$2.16(15)(8)$ & $\cdots$&$\cdots$&$\cdots$\\
CLEO(II)'05~\cite{CLEO:2005rxg} &$\cdots$& $\cdots$&$5.56(27)(23)$&$\cdots$\\
CLEO'10~\cite{CLEO:2010enr}&$\cdots$ &$\cdots$ & $5.52(7)(13)$ & $5.27(7)(14)$ \\
LCSR~\cite{Fu:2020vqd}&$2.082_{-0.314}^{+0.334}$ & $2.066_{-0.310}^{+0.330}$&$5.282_{-0.796}^{+0.847}$&$5.242_{-0.787}^{+0.838}$\\
LCSR~\cite{Wu:2006rd}&$2.12_{-0.09}^{+0.09}$ & $2.01_{-0.08}^{+0.09}$&$5.37_{-0.23}^{+0.24}$&$5.10_{-0.21}^{+0.23}$\\
CCQM~\cite{Ivanov:2019nqd}&$2.96$ & $2.80$&$7.61$&$7.21$ \\
LFQM~\cite{Cheng:2017pcq} &$\cdots$ & $\cdots$&$7.5\pm0.7$& $7.0\pm0.7$ \\
LEET~\cite{Fajfer:2005ug}&$2.2$ & $2.2$&$5.6$&$5.6$ \\
RQM~\cite{Faustov:2019mqr}&$1.92$ & $1.82$&$4.87$&$4.62$ \\
CQM~\cite{Soni:2017eug} &$3.25$ &$3.09$&$8.35$& $7.94$ \\
CQM~\cite{Melikhov:2000yu} &$2.46$ & $\cdots$&$6.24$& $\cdots$ \\
$\chi$UA~\cite{Sekihara:2015iha}&$2.15$ & $1.98$&$5.56$&$5.12$ \\
\hline
\end{tabular}
\end{table*}
To calculate the corresponding decay observables, we extrapolate the LCSR results of the $D\to K^\ast$ TFFs to the full physical region $0\leq q^2\leq(m_D-m_{K^\ast})^2$ with a truncated $z$-series parameterization. The relevant variables are defined as~\cite{Bharucha:2015bzk, Khodjamirian:2010vf},
\begin{equation}
z(q^2)= \frac{\sqrt{t_+-q^2}-\sqrt{t_+-t_0}} {\sqrt{t_+-q^2}+\sqrt{t_+-t_0}},
\end{equation}
where $t_0=t_+(1-\sqrt{1-t_-/t_+})$ and $t_{\pm}=(m_{D}\pm m_V)^2$. The form factors are parameterized as
\begin{align}
F(q^2) = \frac{1}{1-q^2/m_{D_{R,j}}^2} \sum_{k=0}^{2}a_k\left[z(q^2)-z(0)\right]^k,
\end{align}
where, $m_{D_{R,j}}$ stands for a low-lying resonance state of $D$ meson, the parameters of which can be found in the Ref.~\cite{ParticleDataGroup:2026mpi}, and the coefficients $a_k$ are determined by fitting the LCSR results.
Using the extrapolated form factors, we calculate the branching fraction of $D\to K^\ast\ell\nu_\ell$. In the massless-lepton approximation, the helicity amplitudes are given by
\begin{align}
H_{\pm}(q^2) &= (m_D+m_{K^\ast}) A_1^{D\to K^\ast}(q^2) \nonumber\\
&\mp\frac{\sqrt{\lambda(q^2)}}{m_D + m_{K^\ast}} V^{D\to K^\ast}(q^2), \nonumber \\
H_0(q^2) &= \frac{1}{2m_{K^\ast}\sqrt{q^2}} \big[ (m_D^2-m_{K^\ast}^2 - q^2)(m_D + m_{K^\ast}) \nonumber \\
&\times A_1^{D\to K^\ast}(q^2) -\frac{\lambda(q^2)}{m_D+m_{K^\ast}}A_2^{D\to K^\ast}(q^2) \big],
\end{align}
where $\lambda(q^2)=\left(m_D^2+m_{K^\ast}^2-q^2\right)^2-4m_D^2m_{K^\ast}^2$. The branching fraction is then obtained as
\begin{align}
\mathcal{B}(D\to K^\ast\ell\nu_\ell) &= \tau_D\int_{m_{\ell}^2}^{(m_D-m_{K^\ast})^2}dq^2 \, \frac{d\Gamma}{dq^2}.
\end{align}
with
\begin{align}
\frac{d\Gamma}{dq^2} &= \frac{G_F^2|V_{cs}|^2}{192\pi^3m_D^3} \sqrt{\lambda(q^2)} \, q^2 \big[ |H_+(q^2)|^2 \nonumber\\
&+|H_-(q^2)|^2+|H_0(q^2)|^2 \big],
\end{align}
where $G_F=1.166\times10^{-5}~\mathrm{GeV^{-2}}$ is the Fermi constant, the CKM matrix elements $|V_{cs}|=0.969\pm0.005$,  and $\tau_{D}$ is the lifetime of the $D$ meson with $\tau_{D^+}=1.033\pm0.005$ ps and $\tau_{D^0}=0.4103\pm0.001$ ps~\cite{ParticleDataGroup:2026mpi}. Using these inputs, We obtain the branching fractions for the $D\to K^\ast$ semileptonic decays. The different numerical results for $\phi_{2;K^\ast}^{\perp;{\rm I}}$, $\phi_{2;K^\ast}^{\perp;{\rm II}}$ and $\phi_{2;K^\ast}^{\perp;{\rm III}}$ are labeled as work I, II and III, respectively, as summarized in Table~\ref{tab:br}. For comparison, Table~\ref{tab:br} also includes the available experimental data and predictions from other theoretical approaches, such as the BESIII\cite{BESIII:2018jjm, BESIII:2024qnx, BESIII:2025wex, BESIII:2025fso}, CLEO~\cite{CLEO:2005cuk, CLEO:2005rxg, CLEO:2010enr}, PDG~~\cite{ParticleDataGroup:2026mpi}, LQCD~\cite{APE:1994kxx}, LCSR~\cite{Fu:2020vqd, Wu:2006rd}, LFQM~\cite{Cheng:2017pcq}, covariant confining quark model (CCQM)~\cite{Ivanov:2019nqd}, covariant quark model (CQM)~\cite{Soni:2017eug, Melikhov:2000yu}, chiral unitary approach ($\chi$UA)~\cite{Sekihara:2015iha}, large energy effective theory (LEET)~\cite{Fajfer:2005ug}, relativistic quark model (RQM)~\cite{Faustov:2019mqr}, etc. The branching fractions obtained with models $\phi_{2;K^\ast}^{\perp;{\rm I}}$, $\phi_{2;K^\ast}^{\perp;{\rm II}}$ and $\phi_{2;K^\ast}^{\perp;{\rm III}}$ are very close to each other for all four decay channels. The differences among the three models are also much smaller than the corresponding theoretical uncertainties. Within uncertainties, our predictions for the branching fractions of $D^0\to K^{*-}\ell^+\nu_\ell$, $D^+\to \bar{K}^{*0}\ell^+\nu_\ell$ with $\ell=(e,\mu)$ are consistent with the PDG values~\cite{ParticleDataGroup:2026mpi}. Our results for the $D^0\to K^{*-}\mu^+\nu_{\mu}$ decay agree with the LCSR~\cite{Wu:2006rd}, $\chi$UA~\cite{Sekihara:2015iha} predictions and BESIII data~\cite{BESIII:2024qnx}. For the $D^+\to \bar{K}^{\ast0}\mu^+\nu_{\mu}$ decay, our branching fractions are in excellent agreement with the results by LCSR~\cite{Wu:2006rd} and $\chi$UA~\cite{Sekihara:2015iha}.

\section{Summary}\label{Sec.IV}
In this work, we have studied the leading-twist transverse DAs $\phi_{2;V}^\perp(x,\mu)$ of the light vector mesons $\rho$, $K^\ast$, and $\phi$ using SVZ sum rules within BFT. The improved research scheme suggested in Ref.~\cite{Zhong:2021epq} is adopted. The values of the $\xi$ moments $\langle\xi^n\rangle_{2;V}^\perp$ up to $n=14$ are evaluated with an improved sum rule formula \eqref{eq:xin} and exhibited in Tables~\ref{table:xin1} and \ref{table:xin2}. By fitting those values with the least squares method, the corresponding DA behaviors described by the models \eqref{eq:DA_PLP}, \eqref{eq:DA_TF} and \eqref{eq:DA_DSE} are obtained and shown in Fig.~\ref{fig:DA1}. The overall DA shapes from the three models are generally close to each other, but differences remain in some local regions. This situation reminds us that for $\phi_{2;V}^\perp(x,\mu)$, determining the amplitude behavior through moments (including $\xi$ moments, Gegenbauer moments, or other Merlin moments) still needs to consider model dependence. Therefore, more constraints beyond moments need to be taken into account, which will be the content of our subsequent work.

We also varied the number of fitted $\xi$ moments to examine the dependence of the DA behavior on the $\xi$ moments. We found that the low-order $\xi$ moments already constrain the main shapes for the light vector meson leading-twist transverse DAs. This is similar to our research findings on longitudinal DA $\phi_{2;V}^\parallel(x,\mu)$ in Ref.~\cite{Luo:2026dpg}, but different from the case of the pionic leading-twist DA $\phi_{2;\pi}(x,\mu)$~\cite{Zhong:2021epq}. These DA shapes remain generally stable as higher-order $\xi$ moments are included. Higher-order $\xi$ moments provide more nonperturbative constraints to ensure the stability and consistency of the reconstructed DAs.

As an application, we used our $K^\ast$ leading-twist transverse DA $\phi_{2;K^\ast}^\perp(x,\mu)$ to study the semileptonic decay $D\to K^\ast\ell\nu_\ell$ within the LCSR framework. We found that the three models $\phi_{2;K^\ast}^{\perp,{\rm I}}(x,\mu)$, $\phi_{2;K^\ast}^{\perp,{\rm II}}(x,\mu)$ and $\phi_{2;K^\ast}^{\perp,{\rm III}}(x,\mu)$ give very close predictions for $A_1^{D\to K^\ast}(0)$, $A_2^{D\to K^\ast}(0)$, and $V^{D\to K^\ast}(0)$. The relative differences among their central values are all below $0.5\%$ and are much smaller than the corresponding theoretical uncertainties. This is reasonable due to the TFFs and $\phi_{2;K^\ast}^\perp(x,\mu)$ are in a convolutional relationship. We also analyzed the impact of different DAs on the TFFs $A_1^{D\to K^\ast}(0)$, $A_2^{D\to K^\ast}(0)$, and $V^{D\to K^\ast}(0)$, and found that the contributions proportional to $\phi_{2;K^\ast}^\perp(x,\mu)$ are absolutely dominant (see Fig.~\ref{fig:TFFs}), which also highlights the importance of studying $\phi_{2;K^\ast}^\perp(x,\mu)$. In addition, the branching fractions for $D\to K^\ast\ell\nu_\ell$ were obtained and exhibited in Table~\ref{tab:br}, and our values are consistent with the PDG values within uncertainties.

\section{Acknowledgments}
This work was supported in part by the National Natural Science Foundation of China under Grant No. 12265015, the Project of Guizhou Provincial Department of Science and Technology under Grants No. MS[2026]306 and No. CXTD[2025]030.

\appendix
\section{The rest of the condensation terms}\label{App}
In Eq.~(\ref{eq:xinxi0}), $\hat I_{\langle G^2\rangle}(M^2)$, $\hat I_{\langle G^3\rangle}(M^2)$, and $\hat I_{\langle q^4\rangle}(M^2)$ indicate the $\mathcal{O}(m^2)$ quark-mass corrections to the double-gluon, triple-gluon, and four-quark condensates, respectively. Their explicit expressions are given by,
\begin{widetext}
\begin{align}
 \hat{I}_{\langle G^2\rangle}(M^2)&=\frac{\langle\alpha_sG^2\rangle ((-1)^nm_{1}^2+m_2^2)}{72(M^2)^3 \pi }\bigg\{12(-1)^nn\theta(n-1) \Big[-\ln\frac{M^2} {\mu^2}+\psi(n+1)+2\gamma_E\Big]+\theta (n-2)\Big[(6n+3)\psi_3(n)
 \nonumber\\
   &
   -\frac{6 (n+1) ((-1)^n n+1)}{n}\Big] -10 (-1)^n+\theta (n-1)\Big[3\psi_4(n)-12 (-1)^n n\Big]\bigg\},
\end{align}

\begin{align}
\hat{I}_{\langle G^{3}\rangle}(M^{2})&=\frac{\langle g_s^3fG^3\rangle(m_{1}^2+(-1)^nm_2^2)}{3456 (M^2)^4 \pi ^2}\bigg\{48n (3 n+1) \theta(n-1)\Big[-\ln\frac{M^2} {\mu^2}+\psi(n+1)+2\gamma_E \Big]
   +\theta (n-3)\Big[-72 (-1)^n
    \nonumber\\
   &
   \times\psi_1(n) n^2-18\, (5 n+1) n+\,\frac{36 (-1)^n\left(2n^2+n+1\right)}{n-1}\,\Big] -111+\theta (n-2)\,\Big[\,6
   \left(63 n^2-61 n-6\right)+24(-1)^n
    \nonumber\\
   &
   \times n\psi_3(n)-24(-1)^n\Big] +\theta(n-1)\Big[18 (-1)^n n-414 n^2-46 n+48\Big]+9(-1)^n \bigg\},
\end{align}

\begin{align}
 \hat{I}_{\langle q^{4}\rangle}(M^{2})&=\frac{\langle g_s^2\bar{q}q\rangle^2}{5832  \pi^2}\frac{2+\kappa^2}{(M^2)^4} \bigg\{(m_{1}^2+(-1)^nm_2^2)\bigg\{ \left(-\ln\frac{M^2}{\mu^2}+\psi (n+1)+2\gamma_E\right) \bigg(\theta (n-2)\Big[240(2 n^2-2 n+(-1)^n
   \nonumber\\
   &
    +1)\Big]\,-\,54 (-1)^n+\theta (n-1)\Big[\,12\left(8 n^2+\left(9-51(-1)^n\right) n-40\right)\Big]+426\,\bigg)
   + \theta (n-3)\Big[\frac{96 (-1)^n}{n-1} (\,3 n^2-n
    \nonumber\\
   &
   +4)\!-\!24 (15 n^2-7 n+10)\!+\!(-24 (-1)^n(12 n^2\!-\!10 n+5)-120)\psi_1(n)\Big]\!+\!618 (-1)^n+ \theta (n-2)\Big[\frac{(-1)^n}{(n-1) n}
   \nonumber\\
   &
   \times(306 n^3 -212 n^2-574 n+240)+\frac{848 n^4-2326 n^3+2748 n^2-1270 n+240}{(n-1)n}+((-1)^n (54 n-27)-9
   \nonumber\\
   &
   \times(34 n+3)) \psi_3(n)\Big]\!+\!\theta(n-1)\Big[(-1)^n \left(966 n+306+\frac{54}{n}\right)-\frac{2 \left(1012 n^3+29 n^2+271 n-27\right)}{n}\Big]+386\bigg\}\bigg\},
\end{align}
\end{widetext}

with
 \begin{align}
 \label{eq:1.}
&\psi_{1}(n)=\psi^{(0)}\left(\frac{n}{2}\right)-\psi^{(0)}\left(\frac{n-1}{2}\right)-(-1)^n\ln4\nonumber \\
&\psi_{2}(n)=\psi^{(0)}\left(\frac{n-1}{2}\right)-\psi^{(0)}\left(\frac{n-2}{2}\right)+(-1)^{n}\ln4\nonumber\\
&\psi_{3}(n)=\psi^{(0)}\left(\frac{n+1}{2}\right)-\psi^{(0)}\left(\frac{n}{2}\right)+(-1)^n\ln4\nonumber \\
&\psi_{4}(n)=\psi^{(0)}\left(\frac{n+2}{2}\right)-\psi^{(0)}\left(\frac{n+1}{2}\right)-(-1)^{n}\operatorname{ln}4\nonumber
\end{align}

\end{document}